\documentclass[12pt]{article}
\usepackage{wider}
\usepackage{graphicx}
\usepackage{xcolor}
\usepackage{url}

\usepackage[multiple]{footmisc}
\usepackage{cite}
\usepackage{fnpct}

\begin{document}

\newcommand{\sqvb}{\ensuremath{ \langle \!\langle 0 |} }
\newcommand{\sqvk}{\ensuremath{ | 0 \rangle \!\rangle } }
\newcommand{\sqvn}{\ensuremath{ \langle \! \langle 0 |  0 \rangle \! \rangle} }
\newcommand{\wh}{\ensuremath{\widehat}}
\newcommand{\be}{\begin{equation}}
\newcommand{\ee}{\end{equation}}
\newcommand{\bea}{\begin{eqnarray}}
\newcommand{\eea}{\end{eqnarray}}
\newcommand{\ra}{\ensuremath{\rangle}}
\newcommand{\la}{\ensuremath{\langle}}
\newcommand{\rra}{\ensuremath{ \rangle \! \rangle }}
\newcommand{\lla}{\ensuremath{ \langle \! \langle }}
\newcommand{\str}{\rule[-.125cm]{0cm}{.5cm}}
\newcommand{\pr}{\ensuremath{^{\;\prime}}}
\newcommand{\ppr}{\ensuremath{^{\;\prime \prime}}}
\newcommand{\da}{\ensuremath{^\dag}}
\newcommand{\as}{^\ast}
\newcommand{\eps}{\ensuremath{\epsilon}}
\newcommand{\ve}{\ensuremath{\vec}}
\newcommand{\ka}{\kappa}
\newcommand{\non}{\ensuremath{\nonumber}}
\newcommand{\lf}{\ensuremath{\left}}
\newcommand{\rt}{\ensuremath{\right}}
\newcommand{\al}{\ensuremath{\alpha}}
\newcommand{\dfn}{\ensuremath{\equiv}}
\newcommand{\ga}{\ensuremath{\gamma}}
\newcommand{\ti}{\ensuremath{\tilde}}
\newcommand{\wti}{\ensuremath{\widetilde}}
\newcommand{\hs}{\ensuremath{\hspace*{.5cm}}}
\newcommand{\bet}{\ensuremath{\beta}}
\newcommand{\om}{\ensuremath{\omega}}
\newcommand{\kp}{\ensuremath{\kappa}}

\newcommand{\cO}{\ensuremath{{\cal O}}}
\newcommand{\cS}{\ensuremath{{\cal S}}}
\newcommand{\cF}{\ensuremath{{\cal F}}}
\newcommand{\cX}{\ensuremath{{\cal X}}}
\newcommand{\cZ}{\ensuremath{{\cal Z}}}
\newcommand{\cG}{\ensuremath{{\cal G}}}
\newcommand{\cR}{\ensuremath{{\cal R}}}
\newcommand{\cV}{\ensuremath{{\cal V}}}
\newcommand{\cC}{\ensuremath{{\cal C}}}
\newcommand{\cP}{\ensuremath{{\cal P}}}
\newcommand{\cH}{\ensuremath{{\cal H}}}
\newcommand{\cN}{\ensuremath{{\cal N}}}

\newcommand{\pup}{\ensuremath{^{(p)}}}
\newcommand{\prpr}{\ensuremath{\prime \prime }}

\newcommand{\hsp}{\ensuremath{\hspace*{5mm} }}
\newcommand{\sbp}{\ensuremath{_{[p]} }}


\newcommand{\xxx}[1]{}
\newcommand{\yyy}[1]{}
\newcommand{\zzz}[1]{}
\newcommand{\xyz}[1]{}

\title{\bf Bell inequality violation with locality in nonperturbative Everett quantum field theory}
\author{
Mark A. Rubin\\
\mbox{}\\      
markallenrubin@yahoo.com\\ 
}
\date{\today}
\maketitle

\begin{abstract}

A local model of the Einstein-Podolsky-Rosen-Bohm (EPRB) experiment in nonrelativistic Everett quantum field theory, previously analyzed with the help of perturbation theory [M. A. Rubin, {\em Found. Phys.}\/ {\bf 41}, 1236-1262 (2011)], is here treated in a completely nonperturbative manner. The locality of the model is established by making reference to  a field-theoretic version of the Deutsch-Hayden representation.  Perturbation theory is avoided throughout by considering particles and observers in narrow localized wave packets, allowing the use of a self-consistent form of the sudden approximation. The model employs an interpretational rule  that allows for the implementation of ideal measurement in Everett quantum field theory and by virtue of which the existence and locations of Everett  copies of observers subsequent to measurement interactions follow directly from the mathematical formalism.   The  EPRB correlations  that are computed violate Bell inequalities, locality notwithstanding.

\mbox{}

\end{abstract}

\section{Introduction} \label{SecIntro}
\xxx{SecIntro}
\subsection{Quantum field theory,  locality, Deutsch-Hayden representation}\label{SubsecFTrout}
\label{SubsecFTrout}
\xxx{SubsecFTrout}

In classical physics,  locality  of a theory can be established 
by formulating it as a field theory \cite{Lange02}.  Field values at different times and locations are related by local differential equations, and information contained in the fields is carried from place to place in a local manner.  

In quantum field theory (QFT) in the Heisenberg picture (HP), field operators throughout time and space are likewise related by local differential equations. And,  if we make use of the Everett interpretation 
\cite{Everett57, DeWittGraham73, Price95, Barrett99, Vaidman02, Horsman09, Saundersetal10, Wallace12, Wallace13, DeWitt72}, 
nonlocal ``reduction of the state vector'' is not part of the theory.  Are we, then, justified in claiming that Everett HP QFT is of necessity local because its mathematical formulation contains no nonlocal elements?

Not yet.  In the usual representation of HP QFT, there remains a nonlocal element: namely, the time-independent HP state vector, containing information about conditions throughout space at the initial time (i.e., that time at which the 
Schr\"{o}dinger  picture, SP, and the HP coincide.) 
This source of nonlocality can be removed by  applying the Deutsch-Hayden (DH) transformation \cite{DeutschHayden00}, a time-independent unitary transformation that transfers all of the information in the state vector into the operators.  The choice of information-free state vector in the representation resulting from the transformation is arbitrary; in QFT it is natural to choose the vacuum state.  

Since a unitary transformation must be applied to operators as well as to states,   the nonlocality present in the usual-representation HP state vector  can  be transferred by the DH transformation to the DH-representation field operators. 
Information regarding initial conditions can be transferred  
to initial-time operators far from the initial location of the information.  E.g., in the model of an EPRB experiment depicted in Fig. \ref{EPRB_diagram},\footnote{This figure appeared in my  talk of October 24, 2022 \cite[2:42]{Rubintalk}. Note that the labels ``Alice-down'' and ``Bob-down'' in this figure should be ``Alice-ready'' and ``Bob-ready;''  see Sec.~\ref{OmeasS}. 
}
information at the initial-time location of the observer Alice such as the orientation of her analyzer could be transferred to the initial-time location of the entangled-particle pair.  

However, if the model is expanded to include, in addition to fields corresponding to the observers performing the EPRB experiment and the particles they measure, certain auxiliary fields that contain no physical information and do not appear in the Hamiltonian,  the magnitude of this nonlocality can be made arbitrarily small by making sure that at the initial time the observers and the particles are well-localized on the scale of their spatial separation. Subsequent to the initial time, locality is preserved by the locality of the HP equations of motion. 

Unitary transformations such as the DH transformation do not change the values of matrix elements. And, since the auxiliary fields contain no physical information and do not appear in the Hamiltonian or any other operators corresponding to physical quantities, e.g., spin densities, neither they nor their associated wavefunctions appear in matrix elements, although they do appear in expressions for DH-transformed physical operators. For details see \cite[Sec.~3]{Rubin2011}, \cite{Rubin2022}.\footnote{In \cite{Rubin2011} the auxiliary fields are referred to as  ``fictitious'' fields. The locality of the model is there termed ``effective locality,'' since interactions are not point interactions as in relativistic QFT but rather occur over distances small compared to other parameters of the model \cite[Sec.~ 2.1.2]{Rubin2011}.  The nonlocality imparted to the operators by the DH transformation is also over distances small compared to other parameters of the model by virtue of the localization of the wavepackets \cite[Sec.~ 3.3]{Rubin2022}.}

The upshot is that, for a system with initial conditions as described above, and provided a requisite DH transformation exists (which it does for this model \cite[Sec.~3]{Rubin2011}), matrix elements  computed in the usual HP representation and without auxiliary fields are identical to those computed in the manifestly-local DH HP representation with auxiliary fields.  
For simplicity, all calculations in the present paper are performed in the usual HP representation without auxiliary fields.\footnote{For examples of calculations in the DH HP representation see \cite{Rubin2022}.} But, in particular, the matrix elements computed here corresponding to EPRB correlations are the same as would be computed in the manifestly-local DH HP representation with auxiliary fields. 

\begin{figure}[!]
\centering
\vspace*{-4in}
\hspace*{-.7in}
\includegraphics{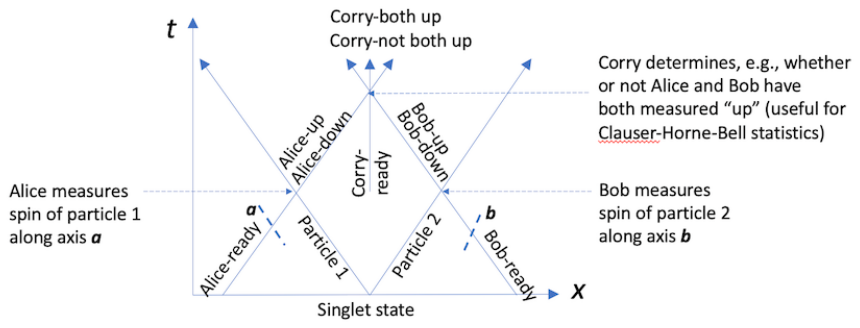}\label{EPRB_diagram}
\vspace*{-4in}
\caption[!]{Everett interpretation of the EPRB experiment.\label{EPRB_diagram}}\end{figure}


\subsection{Bell inequalities, EPRB correlations}\label{SubsecBellstheorem}
\xxx{SubsecBellstheorem}


In light of Bell's analysis\cite{Bell64}, how can 
a local formalism yield the Bell-inequality-violating correlations found in experiments\cite{FreedmanClauser72,AspectGrangierRoger82,AspectDalibardRoger82,Titteletal1998,Weihsetal98,Roweetlal2001,Matsukevich2008,Ansmannetal2009,Scheidletal2010,Giustinaetal2013,Christensenetal2013,Hensenetal2015,Giustinaetal2015,Ballanceetal2015,Shalmetal2015,Hensen2016,Dehollain2016,Rosenfeldetal2017,lietal2018,Storz2023}?
The answer to this question is, of course, that we are using the Everett interpretation, and in Everett quantum theory the violation of the Bell inequalities by the measurement results of the EPRB experiment does not imply nonlocality 
\cite{Rubintalk, Page82, Price95, TimpsonBrown02, Rubin2011,  Rubin01, Vaidman02, Tipler00, Stapp85, Horsman09,  DeutschHayden00,   Bacciagaluppi02,   Deutsch12,  Tipler14, Vaidman15, Bedard25, Tipler86, AlbertLoewer88, Albert92, Vaidman94, Lockwood96, Deutsch96,Vaidman98}



Bell  summarizes the logic leading to the conclusion that nonlocality exists in (non-Everett) quantum theory as follows: ``The EPRB correlations are such that the result of the experiment on one side immediately foretells that on the other, whenever the analyzers happen to be parallel [or antiparallel]\ldots If we do not accept [nonlocal influences], we seem obliged to admit [as an explanation of this fact] that the results on both sides are determined in advance\ldots by signals from the source and by the local [analyzer] settings.  But this has implications for non-parallel settings which conflict with those of quantum mechanics'' \cite[p. 149]{BellBertlmann}.  The implications to which Bell is referring are the requirements that 
EPRB correlations satisfy the Bell inequalities \cite[p. 224]{Norsenbook}.  

In Everett quantum theory the chain of reasoning leading to  these restrictions on correlations collapses at the very outset; there is no unique ``result of the experiment on one side,'' nor a unique result on the other side for which the outcome is foretold.  Rather, after Alice has measured the spin of one member of an entangled pair of spin-1/2 particles and recorded whether she obtained an ``up'' result, two Everett copies of Alice exist at the same location in space, an Alice who recorded spin-up and an Alice who is still in her ready state; similarly for Bob.

Correlations are present in the predicted and experimental results of the EPRB experiment, whatever interpretation of quantum mechanics one wishes to apply to it including, of course, the Everett interpretation, and ``correlations cry out for of an explanation'' \cite[p. 152]{BellBertlmann}.  To model in a way consistent with locality the gathering of the data that shows these correlations, we allow Alice and Bob, after they have made their spin measurements, 
to move until they are near each other and near a third experimenter, Corry, who is capable of detecting and recording whether both Alice and Bob have recorded ``up.''  That is,  we are modeling a Clauser-Horne version \cite{ClauserHorne74} of a Bell experiment. After Corry's interaction with the Alices and Bobs there are two Everett copies of Corry, Corry who detected an Alice and a Bob who both recorded spin and up and Corry who is still in her ready state.  

As will be seen below, these qualitative statements regarding the arising and locations of Everett copies are borne out by the mathematics.   The correlations found in Corry's results, for all choices of Alice's and Bob's analyzer orientations, are explained by and  can be calculated by means of the usual ingredients of QFT, without the need to posit signals, instruction sets \cite{Merminmysteries,Merminspooky} or fluids \cite{Waegellfluids} not present in the quantum formalism.



\subsection{Relation to previous work, organization and purpose of this paper}\label{SubsecQCN}
\xxx{SubsecQCN}

The nonrelativistic QFT model of the EPRB experiment presented and analyzed in \cite{Rubin2011} includes fields corresponding to Alice, Bob, Corry and two entangled particles,  interactions instantiating the measurements the experimenters make, and an interpretational rule. This model is summarized in Sec.~\ref{SecModel} below.  Nonperturbative approximation techniques are introduced in \cite{Rubin2011} and are employed in analyzing the measurements Alice and Bob make on their respective particles. A nonperturbative expression for the HP operator corresponding to Corry after her interaction with Alice and Bob is also obtained. These techniques and results  are summarized in Secs. \ref{approxtech}  and \ref{OmeasS} below. For details left out of these summaries see \cite{Rubin2011}.

The calculation of the EPRB correlations found by Corry, following from her nonperturbative post-interaction HP operator,  is performed in \cite[Sec. 4.2]{Rubin2011} with the help of perturbation theory.  The  correlations thus computed 
correspond to a situation in which Corry fails to register most of the events in which Alice and Bob both measure their respective particles to be spin-up, and they do not violate Bell inequalities.

The purpose of the present paper is to extend the results of  \cite{Rubin2011} by showing how EPRB correlations in QFT can be computed {\em using  only  nonperturbative approximation techniques.}\/   This is done is some detail in Sec.~\ref{corrmeas}  below. The correlations computed there violate Bell inequalities. The results of the paper are summarized and discussed in Sec. \ref{SummaryDiscussion}.  The Appendix examines the way in which information regarding the orientations of Alice's and Bob's analyzers  enters into the model.

\section{The model}\label{SecModel}
\xxx{SecModel}
\subsection{Fields}\label{SubsecFields}
\xxx{SubsecFields}

Henceforth we will 
 refer to Alice, Bob and Corry respectively as observer[1], observer[2]  and the comparator, or $\cO[1]$\/, $\cO[2]$\/  and $\cC$\/ for short. The HP fields whose adjoints create $\cO[1]$\/, $\cO[2]$\/, and $\cC$\/ at location $\vec{x}$\/  and time $t$\/ carry an internal index taking values $0$\/ and $1$\/ corresponding to state of awareness. That is, 
$\wh{\chi}_{[p]0}\da(\vec{x},t), \; p=1,2$\/, create $\cO[p]$\/ in the ready state or state of ignorance, and $\wh{\chi}_{[p]1}\da(\vec{x},t), \; p=1,2$\/, create $\cO[p]$\/ in the state subsequent to having detected a particle spin-up with respect to the analyzer axes
\be
\vec{n}_{[p]}=\left(\sin(\theta_{[p]})\cos(\phi_{[p]}),\; \sin(\theta_{[p]}) \sin(\phi_{[p]}),\; \cos(\theta_{[p]})\right), \; p=1,2.
\label{ndef}
\ee
\xxx{ndef}
\yyy{OL p. 9  (9) w/ mod}
$\wh{\xi}\da_0(\vec{x},t)$\/ creates $\cC$\/ in the ready state, and $\wh{\xi}\da_1(\vec{x},t)$\/ creates $\cC$\/ in the state subsequent to having interacted with $\cO[1]$\/ and $\cO[2]$\/ both being in the states of having detected a particle spin-up.\footnote{``Observers, whether sentient beings or simple machines, are composites of large numbers of elementary quanta, so the fields that create them are to be viewed as effective composite operators.''  See \cite[Sec.~2.2.1]{Rubin2011} and references therein. For a recent examination of this issue see \cite{Tan2026a}.\label{compositefootnote}} 

The particles with which the $\cO[p]$\/ interact to determine if they are spin-up, denoted by  $\cS[p]$\/, are created by the adjoints of $\wh{\phi}_{[p]i}(\vec{x},t)$\/, where $i=1,2$\/ is a two-component spinor index corresponding to spin up, down, along the $x_3$\/ coordinate axis.  All fields are fermionic, obey the usual fermion anticommutation relations and annihilate the vacuum. The quanta created by the adjoints of each of the five fields are distinguishable; we will refer to quanta created by different fields as being of different species.  In particular, note that $\cS[1]$\/ and $\cS[2]$\/ are distinguishable.\footnote{For an example of QFT in the DH representation with indistinguishable particles see \cite{Rubin2022}.}


\subsection{Initial state}\label{SecInitialState}
\xxx{SecInitialState}

The initial time, i.e. that time at which the SP and the HP coincide, will be referred to as $t_0$\/, and SP operators will be denoted by the same symbols as the corresponding HP operators but with no time argument, e.g., $\wh{\xi}_0(\vec{x}) \equiv\wh{\xi}_0(\vec{x},t_0)$\/.  

To model the EPRB experiment we take the initial state (i.e., time-$t_0$\/ SP state = time-independent HP state) to be
\bea
|\psi_{in}\ra&=&\frac{1}{\sqrt{2}}\int  d^3 
\vec{x} \; d^3\vec{y} \; d^3\vec{z} \; d^3\vec{v} \; d^3\vec{w} \;
\psi^\cC_g(\vec{x}) \; \psi^{\cO[1]}_g(\vec{y}) \; \psi^{\cO[2]}_g(\vec{z}) \; \psi^{\cS[1]}_g(\vec{v}) \; \psi^{\cS[2]}_g(\vec{w}) \nonumber\\
&&\wh{\xi}\da_0(\vec{x})\;\wh{\chi}\da_{[1]0}(\vec{y})\;\wh{\chi}\da_{[2]0}(\vec{z})
\left(\wh{\phi}\da_{[1]1}(\vec{v})\;\wh{\phi}\da_{[2]2}(\vec{w})-\wh{\phi}\da_{[1]2}(\vec{v})\;\wh{\phi}\da_{[2]1}(\vec{w})\right)|0\ra.
\label{psiEPRBin}
\eea
\xxx{psiEPRBin}
Here $\psi^{\cS[p]}_g(\vec{x})$\/,  $\psi^{\cO[p]}_g(\vec{x})$\/ and $\psi^\cC_g(\vec{x})$\/ are Gaussian wavepackets centered at
locations $\vec{x}_{\cS[p]}$\/,  $\vec{x}_{\cO[p]}$\/  and  $\vec{x}_\cC$\/ with widths $(\al_{\cS[p]})^{-1/2}$\/,  
$(\al_{\cO[p]})^{-1/2}$\/  and  $( \al_{\cC})^{-1/2}$\/, respectively :
\be
\psi^{\cS[p]}_g(\vec{x})= \left(\frac{\al_{\cS[p]}}{\pi}\right)^{3/4}
                             \exp\left(-\frac{\al_{\cS[p]}|\vec{x}-\vec{x}_{\cS[p]}|^2}{2}
                             +\frac{i m_{\cS[p]} \vec{v}_{\cS[p]}\cdot(\vec{x}-\vec{x}_{\cS[p]})}{\hbar}\right), \hsp p=1,2,
                          \label{psiSpgx} 
\ee
\xxx{psiSpgx}
\be 
\psi^{\cO[p]}_g(\vec{x})=\left(\frac{\al_{\cO[p]}}{\pi}\right)^{3/4}
                             \exp\left(-\frac{\al_{\cO[p]}|\vec{x}-\vec{x}_{\cO[p]}|^2}{2}
                             +\frac{i m_{\cO[p]} \vec{v}_{\cO[p]}\cdot(\vec{x}-\vec{x}_{\cO[p]})}{\hbar}\right), \hsp p=1,2,  \label{psiOpgx}
\ee
\xxx{psiOpgx}
\be
\psi^\cC_g(\vec{x})=\left(\frac{\al_{\cC}}{\pi}\right)^{3/4}
                             \exp\left(-\frac{\al_{\cC}|\vec{x}-\vec{x}_{\cC}|^2}{2}
                             +\frac{i m_{\cC} \vec{v}_{\cC}\cdot(\vec{x}-\vec{x}_{\cC})}{\hbar}\right). \label{psiXigx}
\ee
\xxx{psiXigx}
The imaginary phases in (\ref{psiSpgx})-(\ref{psiXigx}) correspond to free motion of quanta of masses  
$m_{\cS[p]}$\/,   $m_{\cO[p]}$\/ and  $m_{\cC}$\/ with velocities
$\vec{v}_{\cS[p]}$\/,   $\vec{v}_{\cO[p]}$\/ and  $\vec{v}_{\cC}$\/, respectively.  The state $|\psi_{in}\ra$\/ contains one quantum each of $\cO[1]$\/, $\cO[2]$\/ and $\cC$\/, all in their respective ready states, as well as a particle $\cS[1]$\/ and a particle $\cS[2]$\/ in the entangled spin-singlet state.

Define the trajectories
\bea
\vec{x}_{\cS[p]}(t)& \equiv &\vec{x}_{\cS[p]}+\vec{v}_{\cS[p]}(t-t_0),\hsp p=1,2,\nonumber\\
\vec{x}_{\cO[p]}(t)& \equiv &\vec{x}_{\cO[p]}+\vec{v}_{\cO[p]}(t-t_0),\hsp p=1,2,\nonumber\\
\vec{x}_{\cC}(t)& \equiv &\vec{x}_{\cC}+\vec{v}_{\cC}(t-t_0).
\label{trajectories}
\eea
\xxx{trajectories}
We choose the positions and velocities of the initial-state wavepackets (\ref{psiSpgx})-(\ref{psiXigx}) so that the trajectories satisfy
\be
\vec{x}_{\cS[p]}(t_1)=\vec{x}_{\cO[p]}(t_1),\hsp p=1,2,
\label{alignt1}
\ee
\xxx{alignt1}
\be
\vec{x}_{\cO[1]}(t_3)=\vec{x}_{\cO[2]}(t_3)=\vec{x}_{\cC}(t_3),
\label{alignt3}
\ee
\xxx{alignt3}
with $t_0 < t_1 < t_3$\/.

\subsection{Hamiltonian}\label{SecHamiltonian}
\xxx{SecHamiltonian}

The total Hamiltonian is the sum of the usual Hamiltonians for free nonrelativistic fields (see, e.g., \cite[Sec. 2.2]{Brown92}),
 i.e. for $\cS[p]$\/, $p=1,2$\/, 
$\cO[p]$\/, $p=1,2$\/, and $\cC$\/, with two interaction Hamiltonians $\wh{H}^{\cO\cS[p]}_M$\/ and $\wh{H}^{\cC\cO}_M$\/. 

$\wh{H}^{\cO\cS[p]}_M$\/  causes $\cO[p]$\/ to transition out of its ready state into the spin-up-detected state in the presence of $\cS[p]$\/ spin-up: 
\be
\wh{H}^{\cO\cS[p]}_M=\int d^3\vec{x}\;d^3\vec{y}\;\wh{\cH}^{\cO\cS[p]}_M(\vec{x},\vec{y}),\label{HOSpM}
\ee
\xxx{HOSpM}
where
\be
\wh{\cH}^{\cO\cS[p]}_M(\vec{x},\vec{y})=\wh{h}^{\cO[p]}_M(\vec{x})\;f_{[p]}(\vec{x},\vec{y})\;\wh{\cN}^{\cS[p]}_{\vec{n}[p],1}(\vec{y}),\hsp p=1,2,
\label{HOSpMxy}
\ee
\xxx{HOSpMxy}
with
\be
\wh{h}^{\cO[p]}_M(\vec{x})=i\kp\left( \wh{\chi}\da_{[p]1}(\vec{x})\wh{\chi}_{[p]0}(\vec{x})
                                     -\wh{\chi}\da_{[p]0}(\vec{x})\wh{\chi}_{[p]1}(\vec{x})\right),\hsp p=1,2,
\label{hcOpMx}
\ee
\xxx{hcOpMx}
\be
\wh{\cN}^{\cS[p]}_{\vec{n}[p],i}(\vec{x})=\wh{\phi}\da_{\vec{n}[p],[p],i}(\vec{x})\;\wh{\phi}_{\vec{n}[p],[p],i}(\vec{x}),\hsp p=1,2,\;\; i=1,2,
\label{NSpnp1x}
\ee
\xxx{NSpnp1x}
and
\be
f_{[p]}(\vec{x},\vec{y})=\theta(a_{[p]}-|\vec{x}-\vec{y}|),\hsp a_{[p]}> 0,\;\; p=1,2.
\label{fpxy}
\ee
\xxx{fpxy}
$\wh{\cN}^{\cS[p]}_{\vec{n}[p],1}(\vec{x})$\/ ($\wh{\cN}^{\cS[p]}_{\vec{n}[p],2}(\vec{x})$\/) is the number density operator for 
$\cS[p]$\/ polarized spin-up (spin-down) along the axis $\vec{n}[p]$\/ of $\cO[p]$\/'s spin analyzer, where
\be
\wh{\phi}\da_{\vec{n[p]},[p],1}(\vec{x})=e^{-i\phi[p]/2}\cos\left(\frac{\theta[p]}{2}\right)\wh{\phi}\da_{[p]1}(\vec{x})
         +e^{i\phi[p]/2}\sin\left(\frac{\theta[p]}{2}\right)\wh{\phi}\da_{[p]2}(\vec{x}),\label{phinp1}
\ee
\xxx{phinp1}
\be
\wh{\phi}\da_{\vec{n[p]},[p],2}(\vec{x})=-e^{-i\phi[p]/2}\sin\left(\frac{\theta[p]}{2}\right)\wh{\phi}\da_{[p]1}(\vec{x})
         +e^{i\phi[p]/2}\cos\left(\frac{\theta[p]}{2}\right)\wh{\phi}\da_{[p]2}(\vec{x})\label{phinp2}
\ee
\xxx{phinp2}
(see \cite{Greenbergeretal}).

$\wh{H}^{\cC\cO}_M$ causes $\cC$\/ to transition out of its ready state into the both-observers-detected-spin-up state in the presence of 
$\cO[1]$\/ and $\cO[1]$\/ both in their spin-up-detected states:
\be
\wh{H}^{\cC\cO}_M=\int d^3\vec{x}\;d^3\vec{y}\;d^3\vec{z}\;\wh{\cH}^{\cC\cO}_M(\vec{x},\vec{y},\vec{z}),\label{HCOMdef}
\ee
\xxx{HCOMdef}
where
\be
\wh{\cH}^{\cC\cO}_M(\vec{x},\vec{y},\vec{z})=\wh{h}^\cC_M(\vec{x}) \; f^\cC(\vec{x},\vec{y})  f^\cC(\vec{x},\vec{z}) 
\wh{\cN}^{\cO[1]}_1(\vec{y})\wh{\cN}^{\cO[2]}_1(\vec{z}),\label{HdensCOMdef}
\ee
\xxx{HdensCOMdef}
with
\be
\wh{h}^\cC_M(\vec{x})=i\kp_\cC\left(\wh{\xi}\da_1(\vec{x})\; \wh{\xi}_0(\vec{x})-\wh{\xi}\da_0(\vec{x})\; \wh{\xi}_1(\vec{x})\right),
\label{hCMxdef}
\ee
\xxx{hCMxdef}
\be
\wh{\cN}^{\cO[p]}_i(\vec{x})=\wh{\chi}\da_{[p]i}(\vec{x})\;\wh{\chi}_{[p]i}(\vec{x}),\hsp p=1,2,\;i=0,1,
\label{NdensOPixdef}
\ee
\xxx{NdensOPixdef}
and
\be
f_{\cC}(\vec{x},\vec{y})=\theta(a_{\cC}-|\vec{x}-\vec{y}|),\hsp a_{\cC}> 0.
\label{fCxy}
\ee
\xxx{fCxy}
\mbox{}


The interaction ranges $a_{[p]}$\/ and $a_{\cal C}$\/  are positive numbers that are small compared to the distances between any pair of the positions $\vec{x}_{\cS[p]}$\/, $\vec{x}_{\cO[p]}$\/, $\vec{x}_{\cC}$\/, $\vec{x}_{\cO[p]}(t_1)$\/, $\vec{x}_{\cC}(t_3)$\/.

\subsection{Interpretational rule, Everett copies and associated probabilities}\label{SecInterpretation}\xxx{SecInterpretation}

%
%

If for some spatial region $\Omega$\/
\be
\int_\Omega d^3\vec{x} \;\la \psi_{in}| \wh{\cN}^{\cO[p]}_i(\vec{x},t)|\psi_{in}\ra > 0,\label{IR1}
\ee
\xxx{IR1}
where $|\psi_{in}\ra$\/ is the Heisenberg-picture initial state,
then an observer $\cO[p]$\/ in state of awareness $i$\/ exists at time $t$\/. The observer is located
in 
  the smallest $\Omega$\/ for which (\ref{IR1}) holds. The probability associated with 
$\cO[p]$\/-in-state-of-awareness $i$\/ is
\be
P^{[p]}_i(t)=\int_\Omega d^3\vec{x} \la \psi_{in}| \wh{\cN}^{\cO[p]}_i(\vec{x},t)|\psi_{in}\ra. 
\label{IR2}
\ee
\xxx{IR2}
We will refer to this observer as an Everett copy of $\cO[p]$\/.

Similarly, an Everett copy of the comparator  $\cC$\/, in a state of awareness $i$\/, exists at time $t$\/ in the smallest $\Omega$\/ where
\be
\int_\Omega d^3\vec{x} \;\la \psi_{in}| \wh{\cN}^{\cC}_i(\vec{x},t)|\psi_{in}\ra > 0,\label{IC1}
\ee
\xxx{IC1}
and the probability associated with this Everett copy  is
\be
P^{\cC}_i(t)=\int_\Omega d^3\vec{x} \la \psi_{in}| \wh{\cN}^{\cC}_i(\vec{x},t)|\psi_{in}\ra
\label{IC2}
\ee
\xxx{IC2}
where
\be
\wh{\cN}^\cC_i(\vec{x},t)=\wh{\xi}\da_i(\vec{x},t)\;\wh{\xi}_i(\vec{x},t).\label{NCi}
\ee
\xxx{NCi}

This interpretational rule\footnote{For other approaches to localization in quantum field theory see \cite{NewtonWigner49,Knight61,HaagKastler64, Fulling89, Haag92, Wallace06, HalvorsonMueger2007, Brunettietal2015, FewsterRejzner2020, FalconeConti}.}
 is adequate for the limited purpose of the present model.  There is only one quantum of each species, so the number-density operator\footnote {Bell \cite{BeablesQFT} discusses a quantum-field-theoretic model in which the key element is fermion number density, but the number densities in that model are defined at points of a spatial lattice and obey a stochastic time-evolution law rather than the HP equations of motion.} 
 for a species is equivalent to the probability density for the single quantum of that species. And the massive narrow-wavepacket limit (Section \ref{SecMNlimit}) is the limit in which the quantum is in an arbitrarily-narrow single-peaked wavepacket, so the integrated number densities in (\ref{IR1})-(\ref{IC2}) are arbitrarily close to zero for any region $\Omega$\/ not containing the peak.


\section{Approximation techniques}
\label{approxtech}
\xxx{approxtech}
\subsection{Massive narrow-wavepacket (MN) limit}\label{SecMNlimit}
\xxx{SecMNlimit}

We take the widths of the wavepackets in the initial state to be small compared to the interaction ranges $a_{[p]}$\/ and $a_{\cal C}$\/, and we take the masses of the quanta of the corresponding fields to be large enough so that the widths of the wavepackets remain small during the time $\Delta t_{EPRB}$\/ during which the EPRB experiment is carried out.  For mathematical and conceptual (see Sec. \ref{SecInterpretation}) convenience we will 
consider the limiting case of infinitely narrow wavepackets and infinitely massive fields, which we term the massive narrow-wavepacket or MN limit:
\be
\lim_{MN} \al =\infty,\;\;\;\lim_{MN} m=\infty\;\;\;\mbox{\rm s. t.}\;\;\; \lim_{MN}\left(\frac{\al \hbar \Delta t_{EPRB}}{m}\right)=0,
\label{MNlimdef}
\ee
\xxx{MNlimdef}
where $\al^{-1/2}$\/ is the width of the initial wavepacket for the field in question and $m$\/ is the relevant mass
(see (\ref{psiSpgx})-(\ref{psiXigx})).

\subsection{Self-consistent sudden approximation (SCSA)}\label{SecSCSA}
\xxx{SCSA}

The sudden approximation in quantum mechanics \cite[Sec. 20.4]{Bohm51} applies to a situation in which the Hamiltonian changes abruptly over a time interval short compared to other dynamical time scales. The Hamiltonian of the model we are considering (see Sec. \ref{SecHamiltonian}) has no explicit time independence. However the individual quanta are well-localized (see Sec. \ref{SecMNlimit}), and the interaction  Hamiltonians (\ref{HOSpM}), (\ref{HCOMdef}) only act over short distances by virtue of the factors (\ref{fpxy}), (\ref{fCxy}). The geometry of this EPRB experiment, as sketched in Fig. \ref{EPRB_diagram}, then leads us to make use of an approximation in which the interaction Hamiltonians are ignored except during the brief time intervals when quanta are close enough to interact.  During these times of close approach we compute the time-evolution of the HP operators using only the interaction Hamiltonians. Conversely, at other times we compute the time-evolution of the HP operators using only the free Hamiltonians.  

From (\ref{trajectories})-(\ref{alignt3}) we expect $\cS[1]$\/ to be near $\cO[1]$\/ and $\cS[2]$\/ to be near $\cO[2]$\/ at times near $t_1$\/, and $\cO[1]$\/, $\cO[2]$\/  and $\cC$\/ to be near each other at times near $t_3$\/.  
Of course we can only verify that the interaction Hamiltonians may or may not be ignored at any given time by using approximations to solve the equations of motion for the field operators to obtain the number-density operators. It is for this reason that we term this approach the self-consistent sudden approximation (SCSA).


\subsection{Large interaction strength/short interaction time (LIS/SIT) limit }\label{LISSIT}
\xxx{LISSIT}

Let $t_2$\/ and $t_4$\/  be slightly larger than, respectively,  $t_1$\/ and $t_3$\/, and let the time intervals during which the interaction Hamiltonians  dominate be  $[t_1$\/, $t_2]$\/  and $[t_3$\/, $t_4]$\/. To simplify the calculation of the time evolution of the field operators during these time intervals we  take the large interaction strength/short interaction time (LIS/SIT) limit:
\be
\lim \kp =\infty,\;\;\;\lim(t_2-t_1)=0\;\;\;\mbox{\rm s. t.}\;\;\; \lim\left(\frac{\kp(t_2-t_1)}{\hbar}\right)=\frac{\pi}{2},
\label{sudlim12}
\ee
\xxx{sudlim12}
\be
\lim \kp_\cC =\infty,\;\;\;\lim(t_4-t_3)=0\;\;\;\mbox{\rm s. t.} \;\;\;\lim\left(\frac{\kp_\cC(t_4-t_3)}{\hbar}\right)=\frac{\pi}{2}.
\label{sudlim34}
\ee
\xxx{sudlim34}
where  $\kp\/$,  $\kp_\cC$\/ are the coupling constants in the interaction Hamiltonians (see (\ref{hcOpMx}) and 
(\ref{hCMxdef})).  

The choice of $\pi/2$\/ in (\ref{sudlim12}),  (\ref{sudlim12}) means that the interactions will implement ideal measurements, in that in the presence of spin-up $\cS[p]\/$, $\cO[p]$\/ will have transitioned completely out of the ready state, and similarly for $\cC$\/ in the presence of $\cO[1]$\/ and $\cO[2]$\/ both having detected spin-up.\footnote{For the corresponding situation in a quantum computational network see, e.g., \cite[Sec. 4.2]{Rubin 2022b}.}

\subsubsection{Notation for time intervals}\label{timenotation}
\xxx{timenotation}

$t_5$\/ denotes any time after  $t_4$\/.
To indicate a time which is within a  time window  but  is otherwise unspecified the notation $t_{[n-1,n]}$\/ will
be used; i.e.,
\be
t=t_{[n-1,n]} \Rightarrow t_{n-1} \le t \le t_{n}.\label{tnm1n}
\ee
\xxx{tnm1n}

\section{Detection by observers of particle spins up}\label{OmeasS}
\xxx{OmeasS}

Using  the SCSA, the LIS/SIT and the rules for time evolution of HP operators, the $\cO[p]$\/ operator subsequent to the encounter with $\cS[p]$\/ and prior to the encounter with $\cC$\/  is found to be \cite[Sec. 4.1 eq. (82)]{Rubin2011}
$$
\wh{\chi}_{[p]i}(\vec{x},t_{[2,3]})=\int d^3\vec{y}\;d^3\vec{z}\;G^{\cO[p]}(\vec{x}-\vec{y},t_{[2,3]}-t_2)\;
G^{\cO[p]}(\vec{y}-\vec{z},t_{1}-t_0)
$$
\be 
\left(\wh{\chi}_{[p]i}(\vec{z})\wh{Q}_{[p]}(\vec{y})-(-1)^i\;\wh{\chi}_{[p]\bar{\imath}}(\vec{z})\wh{R}_{[p]}\right)
\label{chipizt23final}
\ee
\xxx{chipizt23final}
where $\bar{\imath}$\/ is the complement of $i$\/ 
($\bar{0}=1$\/,  $\bar{1}=0$\/),
$$
\wh{Q}_{[p]}(\vec{y})=1+\sum_{d=1}^\infty\frac{(-1)^d}{(2d)!}\left(\frac{\kp(t_2-t_1)}{\hbar}\right)^{2d}
\prod_{e=1}^{2d}\int d^3\vec{a}_{(e)}\;d^3\vec{b}_{(e)}\;d^3\vec{c}_{(e)}\;
$$
\be
\prod_{f=1}^{2d}f_{[p]}(\vec{y},\vec{a}_{(f)})\;G^{\cS[p]\ast}(\vec{a}_{(f)}-\vec{b}_{(f)},t_1-t_0)\;G^{\cS[p]}(\vec{a}_{(f)}-\vec{c}_{(f)},t_1-t_0)
\prod_{g=1}^{2d}\wh{\phi}\da_{\vec{n}[p],[p],1}(\vec{b}_{(g)})\wh{\phi}_{\vec{n}[p],[p],1}(\vec{c}_{(g)}),
\label{Qpdef}
\ee
\xxx{Qpdef}
$$
\wh{R}_{[p]}(\vec{y})=\sum_{d=0}^\infty\frac{(-1)^d}{(2d+1)!}\left(\frac{\kp(t_2-t_1)}{\hbar}\right)^{2d+1}
\prod_{e=1}^{2d+1}\int d^3\vec{a}_{(e)}\;d^3\vec{b}_{(e)}\;d^3\vec{c}_{(e)}\;
$$
\be
\prod_{f=1}^{2d+1}f_{[p]}(\vec{y},\vec{a}_{(f)})\;G^{\cS[p]\ast}(\vec{a}_{(f)}-\vec{b}_{(f)},t_1-t_0)\;G^{\cS[p]}(\vec{a}_{(f)}-\vec{c}_{(f)},t_1-t_0)
\prod_{g=1}^{2d+1}\wh{\phi}\da_{\vec{n}[p],[p],1}(\vec{b}_{(g)})\wh{\phi}_{\vec{n}[p],[p],1}(\vec{c}_{(g)}),
\label{Rpdef}
\ee
\xxx{Rpdef}
and $G^{\cS[p]}$\/, $G^{\cO[p]}$\/ are 
the first-quantized Schr\"odinger equation Green's functions for the species $\cS[p]$\/ and $\cO[p]$\/,
\be
G^{\cS[p]}(\vec{x}-\vec{y},t-t\pr)=\left(\frac{-2im_{\cS[p]}}{4\pi\hbar(t-t\pr)}\right)^{3/2}\exp\left(\frac{i|\vec{x}-\vec{y}|^2m_{\cS[p]}}{2\hbar(t-t\pr)}\right),
\label{propagatorS}
\ee
\xxx{propagatorS}
\be
G^{\cO[p]}(\vec{x}-\vec{y},t-t\pr)=\left(\frac{-2im_{\cO[p]}}{4\pi\hbar(t-t\pr)}\right)^{3/2}\exp\left(\frac{i|\vec{x}-\vec{y}|^2m_{\cO[p]}}{2\hbar(t-t\pr)}\right).
\label{propagatorO}
\ee
\xxx{propagatorO}

Using (\ref{chipizt23final}), (\ref{NdensOPixdef}) and
(\ref{psiEPRBin}) we find \cite[Sec. 4.1 eq. (94)]{Rubin2011}
\be
\la \psi^E_{in}| \wh{\cN}^{\cO[p]}_i(\vec{x},t_{[2,3]})|\psi^E_{in}\ra=\frac{1}{2}\delta^3(\vec{x}-\vec{x}_{\cO[p]}(t_{[2,3]})),\hsp p=1,2,\;i=0,1.
\label{Opresult}
\ee
\xxx{Opresult}
By the interpretational rule (\ref{IR1}), (\ref{IR2}), there is located  at $\vec{x}_{\cO[p]}(t_{[2,3]}), \; p=1,2,$\/ an observer who has detected a particle spin up
along $\vec{n}[p]$\/, as well as an observer who is still in the ready state. The probability associated with each of these Everett copies is 1/2. 
\section{Detection by comparator of  coincident detection by observers of particle spins up}\label{corrmeas}
\xxx{corrmeas}
\subsection{Comparator operator in terms of partial vectors}
\xxx{secCpartials}
Using  the SCSA, the LIS/SIT and the rules for time evolution of HP operators, the $\cC$\/ operator subsequent to the encounter with $\cO[1]$\/ and $\cO[1]$\/ is found to be  \cite[Sec. 4.2 eqs. (95), (96)]{Rubin2011}
$$
\wh{\xi}_i(\vec{x},t_{[4,5]})=\int d^3\vec{y}\;d^3\vec{y}\pr\;d^3\vec{z}\;d^3\vec{z}\pr\;\hspace*{23in}
$$
$$ 
G^\cC(\vec{x}-\vec{y},t_{[4,5]}-t_4)\;G^\cC(\vec{y}-\vec{y}\pr,t_3-t_2)\;G^\cC(\vec{y}\pr-\vec{z},t_2-t_1)\;G^\cC(\vec{z}-\vec{z}\pr,t_1-t_0)
$$
$$
\left\{\rule[-4mm]{0mm}{15mm}\wh{\xi}_i(\vec{z}\pr)\left[\rule[-2mm]{0mm}{10mm}1+\sum_{n=1}^\infty\frac{(-1)^n}{(2n)!}\left(\frac{\kp_\cC (t_4-t_3)}{\hbar}\right)^{2n}
\prod_{j=1}^{2n}\int d^3\vec{y}_j\; d^3\vec{z}_j\; f^\cC(\vec{y},\vec{y}_j)\;f^\cC(\vec{y},\vec{z}_j)\; \wh{\Xi}_j
\rule[-2mm]{0mm}{10mm}\right]\right.
$$
\be
\left.-(-1)^i\;\wh{\xi}_{\bar{\imath}}(\vec{z}\pr)
\sum_{n=0}^\infty\frac{(-1)^n}{(2n+1)!}\left(\frac{\kp_\cC (t_4-t_3)}{\hbar}\right)^{2n+1}
\prod_{j=1}^{2n+1}\int d^3\vec{y}_j\; d^3\vec{z}_j\; f^\cC(\vec{y},\vec{y}_j)\;f^\cC(\vec{y},\vec{z}_j)\; \wh{\Xi}_j
\rule[-4mm]{0mm}{15mm}\right\},
\label{xixt45}
\ee
\xxx{xixt45}
where
\be
G^{\cC}(\vec{x}-\vec{y},t-t\pr)=\left(\frac{-2im_{\cC}}{4\pi\hbar(t-t\pr)}\right)^{3/2}\exp\left(\frac{i|\vec{x}-\vec{y}|^2m_{\cC}}{2\hbar(t-t\pr)}\right)
\label{propagatorC}
\ee
\xxx{propagatorC}
and
$$
\wh{\Xi}_j=\int d^3\vec{y}\pr_j \;G^{\cO[1]\ast}(\vec{y}_j-\vec{y}\pr_j,t_3-t_2)\int d^3\vec{s}\pr_j \;G^{\cO[1]\ast}(\vec{y}\pr_j-\vec{s}\pr_j,t_1-t_0)
$$
$$
\left(\wh{\chi}\da_{[1]1}(\vec{s}\pr_j)\;\wh{Q}_{[1]}(\vec{y}\pr_j)+\wh{\chi}\da_{[1]0}(\vec{s}\pr_j)\;\wh{R}_{[1]}(\vec{y}\pr_j)\right)
$$
$$
\int d^3\vec{y}\ppr_j \;G^{\cO[1]}(\vec{y}_j-\vec{y}\ppr_j,t_3-t_2)\int d^3\vec{s}\ppr_j \;G^{\cO[1]}(\vec{y}\ppr_j-\vec{s}\ppr_j,t_1-t_0)
$$
$$
\left(\wh{\chi}_{[1]1}(\vec{s}\ppr_j)\;\wh{Q}_{[1]}(\vec{y}\ppr_j)+\wh{\chi}_{[1]0}(\vec{s}\ppr_j)\;\wh{R}_{[1]}(\vec{y}\ppr_j)\right)
$$
$$
\int d^3\vec{z}\pr_j \;G^{\cO[2]\ast}(\vec{z}_j-\vec{z}\pr_j,t_3-t_2)\int d^3\vec{p}\pr_j \;G^{\cO[2]\ast}(\vec{z}\pr_j-\vec{p}\pr_j,t_1-t_0)
$$
$$
\left(\wh{\chi}\da_{[2]1}(\vec{p}\pr_j)\;\wh{Q}_{[2]}(\vec{z}\pr_j)+\wh{\chi}\da_{[2]0}(\vec{p}\pr_j)\;\wh{R}_{[2]}(\vec{z}\pr_j)\right)
$$
$$
\int d^3\vec{z}\ppr_j \;G^{\cO[2]}(\vec{z}_j-\vec{z}\ppr_j,t_3-t_2)\int d^3\vec{p}\ppr_j \;G^{\cO[2]}(\vec{z}\ppr_j-\vec{p}\ppr_j,t_1-t_0)
$$
\be
\left(\wh{\chi}_{[2]1}(\vec{p}\ppr_j)\;\wh{Q}_{[2]}(\vec{z}\ppr_j)+\wh{\chi}_{[2]0}(\vec{p}\ppr_j)\;\wh{R}_{[2]}(\vec{z}\ppr_j)\right).
\label{Xidef}
\ee
\xxx{Xidef}

As described in Sec. \ref{SubsecBellstheorem},  we are interested in the probability that the comparator,  subsequent to its interaction with the observers, detects that both of the observers have detected spin up. So from (\ref{IC1}),  (\ref{IC2}), and (\ref{NCi}), we see that we need to compute 
$\wh{\xi}_1(\vec{x},t_{[4,5]})|\psi_{in}\ra$\/.  Since neither $\wh{\Xi}_j$\/ nor $|\psi_{in}\ra$\/ contains a factor of 
$\wh{\xi}\da_1(\vec{z})$\/, if $i=1$\/ the first term in (\ref{xixt45}) acting on the initial state vanishes. So, using the LIS/SIT condition (\ref{sudlim34}),
$$
\wh{\xi}_1(\vec{x},t_{[4,5]})|\psi_{in}\ra=\int d^3\vec{y}\;d^3\vec{y}\pr\;d^3\vec{z}\;d^3\vec{z}\pr\;\hspace*{23in}
$$
$$ 
G^\cC(\vec{x}-\vec{y},t_{[4,5]}-t_4)\;G^\cC(\vec{y}-\vec{y}\pr,t_3-t_2)\;G^\cC(\vec{y}\pr-\vec{z},t_2-t_1)\;G^\cC(\vec{z}-\vec{z}\pr,t_1-t_0)
$$
\be
\wh{\xi}_0(\vec{z}\pr)
\sum_{n=0}^\infty\frac{(-1)^n}{(2n+1)!}
\left(\frac{\pi}{2}\right)^{2n+1}
\prod_{j=1}^{2n+1}\int d^3\vec{y}_j\; d^3\vec{z}_j\; f^\cC(\vec{y},\vec{y}_j)\;f^\cC(\vec{y},\vec{z}_j)\; \wh{\Xi}_j
\rule[-2mm]{0mm}{10mm}
|\psi_{in}\ra.
\label{xixt45b}
\ee
\xxx{xixt45b}
\yyy{From this, can go to b-1 p. OEFT 1137. Then introduce the term ``partial vector'' as the name for the quantity defined in b. 1 p1139.  Definitions pp. OEFT 1127-1140, 1566-1569, 1626-1631. Base case pp. OEFT 1629-1716.  Induction pp. OEFT 1606-1609.}

We can write (\ref{xixt45b})  as the sum of what we will term partial vectors:
\be
\wh{\xi}_1(\vec{x},t_{[4,5]})|\psi_{in}\ra=\sum_{n=0}^{\infty}|\xi_1(\vec{x},t_{[4,5]}),\psi_{in};n\ra.
\label{sumofpartials}
\ee
\xxx{sumofpartials}
\yyy{b-1 p. OEFT 1626}
The $n^{th}$\/ partial vector, $n=0,1,\ldots$\/, is
$$
|\xi_1(\vec{x},t_{[4,5]}),\psi_{in};n\ra = \int d^3\vec{y}\;G^{\cC}(\vec{x}-\vec{y},t_{[4,5]}-t_4)
\int d^3\vec{z\pr}\;G^{\cC}(\vec{y}-\vec{z\pr},t_3-t_0)\wh{\xi}_0(z\pr)
$$
\be
\frac{(-1)^n}{(2n+1)!}\left(\frac{\pi}{2}\right)^{2n+1}\prod_{(j)=1}^{2n+1}\left(\wh{\Upsilon}_{(j)}(\vec{y})\right)|\psi_{in}\ra,
\label{partvecdef}
\ee
\xxx{partvecdef}
\yyy{b -1 p. OEFT 1629, b 1 p. OEFT 1139}
where we have applied the Green's function combination formula
\be
\int d^3 \vec{x}\ppr G(\vec{x}-\vec{x}\ppr, t-t\ppr)G(\vec{x}\ppr-\vec{x}\pr, t\ppr-t\pr)=G(\vec{x}-\vec{x}\pr, t-t\pr),
\label{Gcombo}
\ee
\xxx{Gcombo}
\yyy{b-2 p. OEFT 1127}
and where
\be
\wh{\Upsilon}_{(j)}(\vec{y})=\int d^3 \vec{y}_{(j)} d^3\vec{z}_{(j)} d^3\vec{\alpha}_{(j)} 
\gamma(\vec{y},\vec{y}_{(j)} ,\vec{z}_{(j)},\vec{\alpha}_{(j)})\wh{\Gamma}(\vec{\alpha}_{(j)}),
\label{Upsilonfactors}
\ee
\xxx{Upsilonfactors}
\yyy{b 1 p. OEFT 1630, b 2 p. 1140}
\be
\vec{\alpha}_{(j)}=(\vec{y}\pr_{(j)},\vec{y}\ppr_{(j)},\vec{z}\pr_{(j)},\vec{z}\ppr_{(j)},\vec{s}\pr_{(j)},\vec{s}\ppr_{(j)},
\vec{p}\pr_{(j)},\vec{p}\ppr_{(j)}),
\label{alphadef}
\ee
\xxx{alphadef}
\yyy{b 2 p. OEFT 1530, b-2 p. OEFT 1139}
\bea
\gamma(y,\vec{y}_{(j)} ,\vec{z}_{(j)},\vec{\alpha}_{(j)}) & = & f^\cC(\vec{y},\vec{y}_{(j)})f^\cC(\vec{y},\vec{z}_{(j)})\nonumber \\
& & G^{\cO[1]\ast}(\vec{y}_{(j)}-\vec{y}\pr_{(j)},t_3-t_2)\;G^{\cO[1]\ast}(\vec{y}\pr_{(j)}-\vec{s}\pr_{(j)},t_1-t_0)
\nonumber \\
& & G^{\cO[1]}(\vec{y}_{(j)}-\vec{y}\ppr_{(j)},t_3-t_2)\;G^{\cO[1]}(\vec{y}\ppr_{(j)}-\vec{s}\ppr_{(j)},t_1-t_0)
\nonumber \\
& & G^{\cO[2]\ast}(\vec{z}_{(j)}-\vec{z}\pr_{(j)},t_3-t_2)\;G^{\cO[2]\ast}(\vec{z}\pr_{(j)}-\vec{p}\pr_{(j)},t_1-t_0)
\nonumber \\
& & G^{\cO[2]}(\vec{z}_{(j)}-\vec{z}\ppr_{(j)},t_3-t_2)\;G^{\cO[2]}(\vec{z}\ppr_{(j)}-\vec{p}\ppr_{(j)},t_1-t_0),
\label{gammadef}
\eea
\xxx{gammadef}
\yyy{b-1 p. OEFT 1139}
and
\bea
\wh{\Gamma}(\vec{\alpha}_{(j)} )&=&
\left(\wh{\chi}\da_{[1]1} (\vec{s}\pr_{(j)})\wh{Q}_{[1]})(\vec{y}\pr_{(j)})+
\wh{\chi}\da_{[1]0}(\vec{s}\pr_{(j)})\wh{R}_{[1]})(\vec{y}\pr_{(j)})\right)
\nonumber\\
&&
\left(\wh{\chi}_{[1]1} (\vec{s}\ppr_{(j)})\wh{Q}_{[1]})(\vec{y}\ppr_{(j)})+
\wh{\chi}_{[1]0}(\vec{s}\ppr_{(j)})\wh{R}_{[1]})(\vec{y}\ppr_{(j)})\right)
\nonumber\\
&&
\left(\wh{\chi}\da_{[2]1} (\vec{p}\pr_{(j)})\wh{Q}_{[2]})(\vec{z}\pr_{(j)})+
\wh{\chi}\da_{[2]0}(\vec{p}\pr_{(j)})\wh{R}_{[2]})(\vec{z}\pr_{(j)})\right)
\nonumber\\
&&
\left(\wh{\chi}_{[2]1} (\vec{p}\ppr_{(j)})\wh{Q}_{[2]})(\vec{z}\ppr_{(j)})+
\wh{\chi}_{[2]0}(\vec{p}\ppr_{(j)})\wh{R}_{[2]})(\vec{z}\ppr_{(j)})\right).
\label{Gammadef}
\eea
\xxx{Gammadef}
\yyy{b 3 p. OEFT 1630}
%

Note that all variables in (\ref{partvecdef})-(\ref{Gammadef}) with subscripts ``$(j)$\/'' are dummy integration variables. So, the subscript is not strictly speaking necessary, and we can also simply write
\be
\wh{\Upsilon}(\vec{y})=\wh{\Upsilon}_{(j)}(\vec{y}),\label{noj1}
\ee
\xxx{noj1}
\be
\left(\wh{\Upsilon}(\vec{y})\right)^{2n+1}=\prod_{(j)=1}^{2n+1}\left(\wh{\Upsilon}_{(j)}(\vec{y})\right),\label{noj2}
\ee
\xxx{noj2}
\yyy{See pp. OEFT 1567-1569, sort of}
etc.  Keeping the subscript can be useful in avoiding dummy-variable name conflicts when doing computations.

We will evaluate the partial vectors (\ref{partvecdef}) using mathematical induction.

\subsection{MN limit formula}
\label{conseqencesMN}
\xxx{conseqencesMN}

An expression that will regularly appear in performing this evaluation is the convolution of the Green's function with the Gaussian wavepacket for the matching species. Leaving the species unspecified we define the time-dependent wavepacket\footnote{Keep in mind, of course, that we are still doing HP field theory, and time evolution resides in the operators!}
\be
\psi_g(\vec{x},t)\equiv \int d^3 \vec{y} \; G(\vec{x}-\vec{y},t-t_0) \psi_g(\vec{y}).
\label{psixt}
\ee
\xxx{psixt}
\yyy{OL p.22 (86)}
In the MN limit it follows from the properties of the Green's functions (\ref{propagatorS}), (\ref{propagatorO})
and (\ref{propagatorC}) and the wavepackets (\ref{psiSpgx})-
(\ref{psiXigx}) 
that \cite[Sec. 4.1 eq. (87)]{Rubin2011}
\be
\lim_{MN}|\psi_g(\vec{y},t)|^2=\delta^3(\vec{y}-\vec{x}(t)),
\label{psiytsq}
\ee
\xxx{psiytsq}
where $\vec{x}(t)$\/ is the trajectory (\ref{trajectories}) for the species in question. From the properties of the delta-function and the absolute value, it follows from (\ref{psiytsq}) that in the MN limit the time-dependent wavepacket vanishes everywhere not on the trajectory $\vec{x}(t)$\/:
\be
\lim_{MN}\psi_g(\vec{y},t)=0,\; \vec{y} \neq \vec{x}(t).
\label{psig0offtraj}
\ee
\xxx{psig0offtraj}
\yyy{b-2 p. OEFT 1302}
So if $q(\vec{y})$\/ is any nonsingular function and $\vec{y}$\/ is not on the trajectory $\vec{x}(t)$\/,
\be
q(\vec{y}) \lim_{MN}\psi_g(\vec{y},t)=q(\vec{x}(t)) \lim_{MN}\psi_g(\vec{y},t),\; \vec{y} \neq \vec{x}(t),
\label{MNtrickofftraj}
\ee
\xxx{MNtrickofftraj}
\yyy{b1, b3, b4 p. OEFT 1303}
since from (\ref{psig0offtraj}) both sides of (\ref{MNtrickofftraj})  are equal to zero. If $\vec{y}$\/ is on  the trajectory $\vec{x}(t)$\/,
\be
q(\vec{y}) \lim_{MN}\psi_g(\vec{y},t)=q(\vec{x}(t)) \lim_{MN}\psi_g(\vec{y},t),\; \vec{y} = \vec{x}(t).
\label{MNtrickontraj}
\ee
\xxx{MNtrickontraj}
\yyy{b 2 p. OEFT 1303}
From (\ref{MNtrickofftraj}) and (\ref{MNtrickontraj}) we obtain what we will term the MN limit formula:
\be
q(\vec{y}) \lim_{MN}\psi_g(\vec{y},t)=q(\vec{x}(t)) \lim_{MN}\psi_g(\vec{y},t)
\label{MNtrick}
\ee
\xxx{MNtrick}
\yyy{b-1 p. OEFT 1303}
for any value of $\vec{y}$\/.

We will thus have the option of swapping  out $q(\vec{y})$\/ in favor of  $q(\vec{x}(t))$\/ in any term in which  a factor of $\lim_{MN}\psi_g(\vec{y},t)$\/ is present, facilitating in many cases performing integration over $\vec{y}$\/.

\subsection{Partial vector base case}
\label{partvecbasecase}
\xxx{partvecbasecase}
The base case for evaluating the partial vectors using mathematical induction is (\ref{partvecdef}) with $n=0$\/, i.e.,
$$
|\xi_1(\vec{x},t_{[4,5]}),\psi_{in};0\ra = \int d^3\vec{y}\;G^{\cC}(\vec{x}-\vec{y},t_{[4,5]}-t_4)
\int d^3\vec{z\pr}\;G^{\cC}(\vec{y}-\vec{z\pr},t_3-t_0)\wh{\xi}_0(z\pr)
$$
\be
\frac{\pi}{2}
\wh{\Upsilon}_{(1)}(\vec{y})|\psi_{in}\ra,
\label{partvecbasecase}
\ee
\xxx{partvecbasecase}
\yyy{b-1 p. 1630}
where, from (\ref{Upsilonfactors}),
\be
\wh{\Upsilon}_{(1)}(\vec{y})|\psi_{in}\ra=\int d^3 \vec{y}_{(1)} d^3\vec{z}_{(1)} d^3\vec{\alpha}_{(1)} 
\gamma(y,\vec{y}_{(1)} ,\vec{z}_{(1)},\vec{\alpha}_{(1)})\wh{\Gamma}(\vec{\alpha}_{(1)})|\psi_{in}\ra.
\label{Upsilonpsiin}
\ee
\xxx{Upsilonpsiin}
\yyy{b 1 p. OEFT 1630, b 2 p. 1140}\
From (\ref{psiEPRBin}), (\ref{Qpdef}) and (\ref{Rpdef}) we see that neither $|\psi_{in}\ra$\/, $\wh{Q}_{[p]}$\/ nor
$\wh{R}_{[p]}$\/  contain factors of $\wh{\chi}\da_{[1]1}$\/ or $\wh{\chi}\da_{[2]1}$\/.  So, using (\ref{Gammadef}), the nonzero terms in $\wh{\Gamma}(\vec{\alpha}_{(1)})|\psi_{in}\ra$\/ are
\bea
\wh{\Gamma}(\vec{\alpha}_{(1)})|\psi_{in}\ra &=&
\left(\wh{\chi}\da_{[1]1}(\vec{s}\pr_{(1)})\wh{Q}_{[1]}(\vec{y}\pr_{(1)})+
\wh{\chi}\da_{[1]0}(\vec{s}\pr_{(1)})\wh{R}_{[1]}(\vec{y}\pr_{(1)})\right)\wh{\chi}_{[1]0}(\vec{s}\ppr_{(1)})\wh{R}_{[1]}(\vec{y}\ppr_{(1)})\nonumber\\
&&\left(\wh{\chi}\da_{[2]1}(\vec{p}\pr_{(1)})\wh{Q}_{[2]}(\vec{z}\pr_{(1)})+
\wh{\chi}\da_{[2]0}(\vec{p}\pr_{(1)})\wh{R}_{[2]}(\vec{z}\pr_{(1)})\right)\wh{\chi}_{[2]0}(\vec{p}\ppr_{(1)})\wh{R}_{[2]}(\vec{z}\ppr_{(1)})|\psi_{in}\ra\nonumber\\ 
&& \label{Gammapsi}
\eea
\xxx{Gammapsi}
\yyy{b2 p. OEFT 1631} 
or, expanding,
\bea
\wh{\Gamma}(\vec{\alpha}_{(1)})|\psi_{in}\ra &=&
\wh{\chi}\da_{[1]0}(\vec{s}\pr_{(1)})\wh{R}_{[1]}(\vec{y}\pr_{(1)})\wh{\chi}_{[1]0}(\vec{s}\ppr_{(1)})\wh{R}_{[1]}(\vec{y}\ppr_{(1)})
\wh{\chi}\da_{[2]0}(\vec{p}\pr_{(1)})\wh{R}_{[2]}(\vec{z}\pr_{(1)})\wh{\chi}_{[2]0}(\vec{p}\ppr_{(1)})\wh{R}_{[2]}(\vec{z}\ppr_{(1)})|\psi_{in}\ra\nonumber\\
&+&
\wh{\chi}\da_{[1]1}(\vec{s}\pr_{(1)})\wh{Q}_{[1]}(\vec{y}\pr_{(1)})\wh{\chi}_{[1]0}(\vec{s}\ppr_{(1)})\wh{R}_{[1]}(\vec{y}\ppr_{(1)})
\wh{\chi}\da_{[2]0}(\vec{p}\pr_{(1)})\wh{R}_{[2]}(\vec{z}\pr_{(1)})\wh{\chi}_{[2]0}(\vec{p}\ppr_{(1)})\wh{R}_{[2]}(\vec{z}\ppr_{(1)})|\psi_{in}\ra\nonumber\\
&+&
\wh{\chi}\da_{[1]1}(\vec{s}\pr_{(1)})\wh{Q}_{[1]}(\vec{y}\pr_{(1)})\wh{\chi}_{[1]0}(\vec{s}\ppr_{(1)})\wh{R}_{[1]}(\vec{y}\ppr_{(1)})
\wh{\chi}\da_{[2]1}(\vec{p}\pr_{(1)})\wh{Q}_{[2]}(\vec{z}\pr_{(1)})\wh{\chi}_{[2]0}(\vec{p}\ppr_{(1)})\wh{R}_{[2]}(\vec{z}\ppr_{(1)})|\psi_{in}\ra\nonumber\\
&+&
\wh{\chi}\da_{[1]0}(\vec{s}\pr_{(1)})\wh{R}_{[1]}(\vec{y}\pr_{(1)})\wh{\chi}_{[1]0}(\vec{s}\ppr_{(1)})\wh{R}_{[1]}(\vec{y}\ppr_{(1)})
\wh{\chi}\da_{[2]1}(\vec{p}\pr_{(1)})\wh{Q}_{[2]}(\vec{z}\pr_{(1)})\wh{\chi}_{[2]0}(\vec{p}\ppr_{(1)})\wh{R}_{[2]}(\vec{z}\ppr_{(1)})|\psi_{in}\ra.\nonumber\\
&&
\label{Gammapsiexp}
\eea
\xxx{Gammapsiexp}
\yyy{b2 p. OEFT 1631} 

\zzz{NEXT: replace last term in RHS b1 p. OEFT 1632 with A1-A2 from succeeding pages. Do induction for A1, then A2. Just doing this piece (R psi) should have all the tricks: zipper;  dance of the dummies; MN. After than, lots of ``similarly.'' Hopefully. Oh, keep an eye out, at some point(s) need to explicitly do r=2 case separately before doing induction for general r.}

To begin to evaluate the first term on the right-hand side of (\ref{Gammapsiexp}) we make use of (\ref{psiEPRBin})  and (\ref{Rpdef}):
$$
\wh{R}_{[2]}(\wh{z}\ppr_{(1)})|\psi_{in}\ra
$$
$$
=\frac{1}{\sqrt{2}}\int d^3\vec{x}\ppr d^3\vec{y}\ppr d^3\vec{z}\ppr d^3\vec{v}\ppr d^3\vec{w}\ppr 
\psi_g^{\cC}(\vec {x}\ppr) \psi_g^{\cO[1]}(\vec {y}\ppr) \psi_g^{\cO[2]}(\vec {z}\ppr) \psi_g^{\cS[1]}(\vec {v}\ppr)
\psi_g^{\cS[2]}(\vec {w}\ppr) 
$$
$$
\wh{\xi}\da_0(\vec{x}\ppr) \wh{\chi}\da_{[1]0}(\vec{y}\ppr)  \wh{\chi}\da_{[2]0}(\vec{z}\ppr)
$$
$$
\sum_{d=0}^\infty\frac{(-1)^d}{(2d+1)!}\left( \frac{\pi}{2} \right)^{2d+1}\prod_{e=1}^{2d+1}
\int d^3\vec{a}_{(e)} d^3\vec{b}_{(e)} d^3\vec{c}_{(e)}
$$
$$
f_{[2}](\vec{z}\ppr_{(1)},\vec{a}_{(e)})\;G^{\cS[2]\ast}(\vec{a}_{(e)}-\vec{b}_{(e)},t_1-t_0)\;
G^{\cS[2]}(\vec{a}_{(e)}-\vec{c}_{(e)},t_1-t_0)
$$
\be
\left(|A_1(2d+1)\ra-|A_2(2d+1)\ra\right)\label{Rpsi}
\ee
\xxx{Rpsi}
\yyy{b1 p. OEFT 1632}
where
\bea
|A_1(r)\ra&=&\wh{\phi}\da_{[1]1}(\vec{v}\ppr)\prod_{e\pr=1}^r
\wh{\phi}\da_{\vec{n}[2],[2],1}(\vec{b}_{(e\pr)})\; \wh{\phi}_{\vec{n}[2],[2],1}(\vec{c}_{(e\pr)}),
\wh{\phi}\da_{[2]2}(\vec{w}\ppr) |0\ra, \label{A1r}\\ 
|A_2(r)\ra&=&\wh{\phi}\da_{[1]2}(\vec{v}\ppr)\prod_{e\pr=1}^r
\wh{\phi}\da_{\vec{n}[2],[2],1}(\vec{b}_{(e\pr)})\; \wh{\phi}_{\vec{n}[2],[2],1}(\vec{c}_{(e\pr)}),
\wh{\phi}\da_{[2]1}(\vec{w}\ppr) |0\ra. \label{A2r}
\eea
\xxx{A1r}
\yyy{b2 p. OEFT 1633}
\xxx{A2r}
\yyy{b2 p. OEFT 1637, b2 p. OEFT 1635}
Using (\ref{ndef}) and the adjoint of (\ref{phinp1}), 
\be
|A_1(1)\ra=e^{-i\phi_{[2]}/2}\sin \left(\frac{\theta_{[2]}}{2}\right)
\delta^3(\vec{c}_{(1)}-\vec{w}\ppr)\; \wh{\phi}\da_{[1]1}(\vec{v}\ppr)
\wh{\phi}\da_{\vec{n}[2],[2],1}(\vec{b}_{(1)})|0\ra. \label{A11}
\ee
\xxx{A11}
\yyy{b-1 p. OEFT 1633}
From (\ref{A1r}) the succession rule for $|A_1(r)\ra$\/ is 
\be
|A_1(r+1)\ra=\wh{\phi}\da_{\vec{n}[2],[2],1}(\vec{b}_{(r+1)})\wh{\phi}_{\vec{n}[2],[2],1}(\vec{c}_{(r+1)})|A_1(r)\ra.
\label
{A1rsuccession}
\ee
\xxx{A1rsuccession}
\yyy{b1 p. OEFT 1634}
Using (\ref{A11}) and (\ref{A1rsuccession}) mathematical induction gives
\be
|A_1(r)\ra=e^{-i\phi_{[2]}/2}\;\sin\left(\frac{\theta_{[2]}}{2}\right)\prod_{e\pr=1}^r \delta^3(\vec{c}_{e\pr)}-\vec{b}_{(e\pr-1)})
\wh{\phi}\da_{[1]1}(\vec{v}\ppr)\wh{\phi}\da_{\vec{n}[2],[2],1}(\vec{b}_{(r)})|0\ra
\label{A1rdone}
\ee
\xxx{A1rdone}
\yyy{b2 p. OEFT-1636}
where we have renamed the dummy integration variable $\vec{w}\ppr$\/,
\be
\vec{b}_{(0)}=\vec{w}\ppr.
\label{renamewpprtob0}
\ee
\xxx{renamewpprtob0}
\yyy{b2 p. OEFT-1636, b2 p. 1635}
Similarly,
\be
|A_2(r)\ra=e^{i\phi_{[2]}/2}\;\cos\left(\frac{\theta_{[2]}}{2}\right)\prod_{e\pr=1}^r \delta^3(\vec{c}_{e\pr)}-\vec{b}_{(e\pr-1)})
\wh{\phi}\da_{[1]2}(\vec{v}\ppr)\wh{\phi}\da_{\vec{n}[2],[2],1}(\vec{b}_{(r)})|0\ra.
\label{A2rdone}
\ee
\xxx{A2rdone}
\yyy{b2 p. OEFT-1640} 
Using (\ref{A1rdone}), (\ref{renamewpprtob0}) and (\ref{A2rdone})  in (\ref{Rpsi}),
\zzz{\color{red} \bf Sun Sept 13 7:33pm, NEXT, change below to match b1 p. 1642 with b2 p. 1643}
$$
\wh{R}_{[2]}(\wh{z}\ppr_{(1)})|\psi_{in})
$$
$$
=\frac{1}{\sqrt{2}}\int d^3\vec{x}\ppr d^3\vec{y}\ppr d^3\vec{z}\ppr d^3\vec{v}\ppr d^3\vec{b}_{(0)} 
\psi_g^{\cC}(\vec {x}\ppr) \psi_g^{\cO[1]}(\vec {y}\ppr) \psi_g^{\cO[2]}(\vec {z}\ppr) \psi_g^{\cS[1]}(\vec {v}\ppr)
\psi_g^{\cS[2]}(\vec {b}_{(0)}) 
$$
$$
\wh{\xi}\da_0(\vec{x})\ppr \wh{\chi}\da_{[1]0}(\vec{y}\ppr)  \wh{\chi}\da_{[2]0}(\vec{z}\ppr)
$$
$$
\left(e^{-i\phi_{[2]/2}}\sin\left(\frac{\theta_{[2]}}{2}\right)\wh{\phi}\da_{[1]1}(\vec{v}\ppr)-
e^{i\phi_{[2]/2}}\cos\left(\frac{\theta_{[2]}}{2}\right)\wh{\phi}\da_{[1]2}(\vec{v}\ppr)\right)
$$
\be
\sum_{d=0}^\infty\frac{(-1)^d}{(2d+1)!}\left( \frac{\pi}{2} \right)^{2d+1}
|Z\pr(2d+1)\ra \label{Rpsi2}
\ee
\xxx{Rpsi2}
\yyy{b1 p. OEFT 1642, b2 p. OEFT 1643}
where we have performed the integration over $\vec{c}_{(e)}$\/, $e=1,\ldots,2d+1$\/, and where
$$
|Z\pr(r)\ra=\prod_{e=1}^{r}
\int d^3\vec{a}_{(e)} d^3\vec{b}_{(e)} \;f_{[2]}(\vec{z}\ppr_{(1)},\vec{a}_{(e)})\;
$$
\be
G^{\cS[2]\ast}(\vec{a}_{(e)}-\vec{b}_{(e)},t_1-t_0)\;
G^{\cS[2]}(\vec{a}_{(e)}-\vec{b}_{(e-1)},t_1-t_0)
\wh{\phi}\da_{\vec{n}[2],[2],1}(\vec{b}_{(r)})|0\ra. \label{Zppr}
\ee
\xxx{Zppr}
\yyy{b2, p. OEFT 1643}

\zzz{\color{red}\bf NB To do the succession rule b-1 p. OEFT 1645 need r at least 2 on l. 2 of this box , so we are computing Z for argument at least 3. So Z(1) AND Z(2) needed to get going.  Comment on this in text.}

\zzz{\bf NEXT: Mon., Sept. 14, 2026,  3:56pm. Start with b-1 p. OEFT-1643 (also recheck last page or so.)}

From (\ref{Zppr}) with $r=1$\/,
$$
|Z\pr(1)\ra=
\int d^3\vec{a}_{(1)} d^3\vec{b}_{(1)} \;f_{[2]}(\vec{z}\ppr_{(1)},\vec{a}_{(1)})\;
$$
\be
G^{\cS[2]\ast}(\vec{a}_{(1)}-\vec{b}_{(1)},t_1-t_0)\;
G^{\cS[2]}(\vec{a}_{(1)}-\vec{b}_{(0)},t_1-t_0)
\wh{\phi}\da_{\vec{n}[2],[2],1}(\vec{b}_{(1)})|0\ra. \label{Zppr1}
\ee
\xxx{Zppr1}
\yyy{b-1, p. OEFT 1643}

Taking $r=2$\/ in (\ref{Zppr}), 
$$
|Z\pr(2)\ra=
\int d^3\vec{a}_{(2)} d^3\vec{b}_{(2)} d^3\vec{a}_{(1)} d^3\vec{b}_{(1)}\;
f_{[2}](\vec{z}\ppr_{(1)},\vec{a}_{(2)})f_{[2}](\vec{z}\ppr_{(1)},\vec{a}_{(1)})\;
$$
$$
G^{\cS[2]\ast}(\vec{a}_{(2)}-\vec{b}_{(2)},t_1-t_0)\;
G^{\cS[2]}(\vec{a}_{(2)}-\vec{b}_{(1)},t_1-t_0)
$$
$$
G^{\cS[2]\ast}(\vec{a}_{(1)}-\vec{b}_{(1)},t_1-t_0)\;
G^{\cS[2]}(\vec{a}_{(1)}-\vec{b}_{(0)},t_1-t_0)
$$
$$
\wh{\phi}\da_{\vec{n}[2],[2],1}(\vec{b}_{(2)})|0\ra
$$
$$
=
\int d^3\vec{a}_{(2)} d^3\vec{b}_{(2)} d^3\vec{a}_{(1)} \;
f_{[2}](\vec{z}\ppr_{(1)},\vec{a}_{(2)})f_{[2}](\vec{z}\ppr_{(1)},\vec{a}_{(1)})\;
$$
$$
G^{\cS[2]\ast}(\vec{a}_{(2)}-\vec{b}_{(2)},t_1-t_0)\;
G^{\cS[2]}(\vec{a}_{(1)}-\vec{b}_{(0)},t_1-t_0)
$$
$$
\delta^3(\vec{a}_{(2)}-\vec{a}_{(1)})
$$
$$
\wh{\phi}\da_{\vec{n}[2],[2],1}(\vec{b}_{(2)})|0\ra
$$
$$
=
\int d^3\vec{b}_{(2)} d^3\vec{a}_{(1)} \;
f_{[2}](\vec{z}\ppr_{(1)},\vec{a}_{(1)})\;
$$
$$
G^{\cS[2]\ast}(\vec{a}_{(1)}-\vec{b}_{(2)},t_1-t_0)\;
G^{\cS[2]}(\vec{a}_{(1)}-\vec{b}_{(0)},t_1-t_0)
\wh{\phi}\da_{\vec{n}[2],[2],1}(\vec{b}_{(2)})|0\ra
$$
$$
=
\int d^3\vec{b}_{(1)} d^3\vec{a}_{(1)} \;
f_{[2}](\vec{z}\ppr_{(1)},\vec{a}_{(1)})\;
$$
\be
G^{\cS[2]\ast}(\vec{a}_{(1)}-\vec{b}_{(1)},t_1-t_0)\;
G^{\cS[2]}(\vec{a}_{(1)}-\vec{b}_{(0)},t_1-t_0)
\wh{\phi}\da_{\vec{n}[2],[2],1}(\vec{b}_{(1)})|0\ra, \label{Zppr2}
\ee
\xxx{Zppr2}
\yyy{b1, p. OEFT p. 1644}
\zzz{\bf NEXT: Mon., Sept. 14, 2026,  10:27pm. Start with 3d member on RHS of b1 p. OEFT-1644 (also recheck last few pages or so.)}
where we have used the Green's function relation
\be
\int \; d^3\vec{x}\ppr\; G\as(\vec{x}\pr-\vec{x}\ppr, t_1-t_0)
G(\vec{x}-\vec{x}\ppr, t_1-t_0)=\delta^3(\vec{x}-\vec{x}\pr) \label{GstarGdelta}
\ee
\xxx{GstarGdelta}
\yyy{b-1 p. OEFT-1352}
as well as the relations, following from (\ref{fpxy}), (\ref{fCxy}),
\bea
\left(f_{[p]}(\vec{x},\vec{y})\right)^2&=&f_{[p]}(\vec{x},\vec{y}), \; p=1,2, \label{fpsq}\\
f_{\cC}(\vec{x},\vec{y})^2&=&f_{\cC}(\vec{x},\vec{y}) \label{fcCsq}
\eea
\xxx{fpsq, fcCsq}
\yyy{(19), (24), OL pp. 10,11}
and where we have renamed the dummy integration variable $\vec{b}_{(2)}$\/ to  $\vec{b}_{(1)}$\/. 

For $r \ge 2$\/, we obtain from (\ref{Zppr}) the succesion formula
\bea
|Z\pr(r+1)\ra&=&\prod_{e=1}^{r+1}\int d^3\vec{a}_{(e)}f_{[2]}(\vec{z}\ppr_{(1)}\vec{a}_{(e)})\nonumber\\
&&\int d^3\vec{b}_{(r+1)}\;\int d^3\vec{b}_{(r)}\;\prod_{g=1}^{r-1}\int d^3 \vec{b}_{(g)}\nonumber\\
&&G^{\cS[2]*}(\vec{a}_{(r+1)}-\vec{b}_{(r+1)},t_1-t_0)\;G^{\cS[2]}(\vec{a}_{(r+1)}-\vec{b}_{(r)},t_1-t_0)\nonumber\\
&&G^{\cS[2]*}(\vec{a}_{(r)}-\vec{b}_{(r)},t_1-t_0)\;G^{\cS[2]}(\vec{a}_{(r)}-\vec{b}_{(r-1)},t_1-t_0)\nonumber\\
&&\prod_{f=1}^{r-1}G^{\cS[2]*}(\vec{a}_{(f)}-\vec{b}_{(f)},t_1-t_0)\;G^{\cS[2]}(\vec{a}_{(f)}-\vec{b}_{(f-1)},t_1-t_0)\nonumber\\
&&\wh{\phi}\da_{\vec{n}[2],[2],1}(\vec{b}_{(r+1)})|0\ra\nonumber\\
&=&\prod_{e=1}^{r+1}\int d^3\vec{a}_{(e)}f_{[2]}(\vec{z}\ppr_{(1)},\vec{a}_{(e)})\nonumber\\
&&\int d^3\vec{b}_{(r+1)}\;\prod_{g=1}^{r-1}\int d^3 \vec{b}_{(g)}\nonumber\\
&&G^{\cS[2]*}(\vec{a}_{(r+1)}-\vec{b}_{(r+1)},t_1-t_0)
G^{\cS[2]}(\vec{a}_{(r)}-\vec{b}_{(r-1)},t_1-t_0)\nonumber\\
&&\delta^3(\vec{a}_{(r+1)}-\vec{a}_{(r)})\nonumber\\
&&\prod_{f=1}^{r-1}G^{\cS[2]*}(\vec{a}_{(f)}-\vec{b}_{(f)},t_1-t_0)\;G^{\cS[2]}(\vec{a}_{(f)}-\vec{b}_{(f-1)},t_1-t_0)\nonumber\\
&&\wh{\phi}\da_{\vec{n}[2],[2],1}(\vec{b}_{(r+1)})|0\ra\nonumber\\
&=&\prod_{e=1}^{r}\int d^3\vec{a}_{(e)}f_{[2]}(\vec{z}\ppr_{(1)},\vec{a}_{(e)})\nonumber\\
&&\int d^3\vec{b}_{(r+1)}\;\prod_{g=1}^{r-1}\int d^3 \vec{b}_{(g)}\nonumber\\
&&G^{\cS[2]*}(\vec{a}_{(r)}-\vec{b}_{(r+1)},t_1-t_0)\;
G^{\cS[2]}(\vec{a}_{(r)}-\vec{b}_{(r-1)},t_1-t_0)\nonumber\\
&&\prod_{f=1}^{r-1}G^{\cS[2]*}(\vec{a}_{(f)}-\vec{b}_{(f)},t_1-t_0)\;G^{\cS[2]}(\vec{a}_{(f)}-\vec{b}_{(f-1)},t_1-t_0)\nonumber\\
&&\wh{\phi}\da_{\vec{n}[2],[2],1}(\vec{b}_{(r+1)})|0\ra.\label{Zprsuccession}
\eea
\xxx{Zprsuccession}
\yyy{b-1 p. OEFT-1645 thru p. OEFT-1646}
$\vec{b}_{(r)}$\/ no longer appears in the above expression, so we are free to rename the dummy integration variable 
$\vec{b}_{(r+1)}$\/ to be $\vec{b}_{(r)}$\/.  Using (\ref{Zppr}), (\ref{Zprsuccession}) becomes
\be
|Z\pr(r+1)\ra=|Z\pr(r)\ra, \; r \ge 2, \; \label{Zprzuccessionrge2}
\ee
\xxx{Zprzuccessionrge2}
\yyy{b 2 p. OEFT-1643, b 1 p. OEFT 1647}
and with  (\ref{Zppr1}), (\ref{Zppr2}) we obtain
$$
|Z\pr(r)\ra=
\int d^3\vec{a}_{(1)} d^3\vec{b}_{(1)} \;f_{[2}](\vec{z}\ppr_{(1)},\vec{a}_{(1)})\;
$$
\be
G^{\cS[2]\ast}(\vec{a}_{(1)}-\vec{b}_{(1)},t_1-t_0)\;
G^{\cS[2]}(\vec{a}_{(1)}-\vec{b}_{(0)},t_1-t_0)
\wh{\phi}\da_{\vec{n}[2],[2],1}(\vec{b}_{(1)})|0\ra, \; r \ge 1. \label{Zpprall}
\ee
\xxx{Zpprall}
\yyy{b2 p. OEFT-1648}
Using (\ref{Zpprall}) in (\ref{Rpsi2}) 
$$
\wh{R}_{[2]}(\wh{z}\ppr_{(1)})|\psi_{in}\ra
$$
$$
=\frac{1}{\sqrt{2}}\int d^3\vec{x}\ppr d^3\vec{y}\ppr d^3\vec{z}\ppr d^3\vec{v}\ppr d^3\vec{b}_{(0)}
\psi_g^{\cC}(\vec {x}\ppr) \psi_g^{\cO[1]}(\vec {y}\ppr) \psi_g^{\cO[2]}(\vec {z}\ppr) \psi_g^{\cS[1]}(\vec{v}\ppr)
\psi_g^{\cS[2]}(\vec {b}_{(0)}) 
$$
$$
\wh{\xi}\da_0(\vec{x})\ppr \wh{\chi}\da_{[1]0}(\vec{y}\ppr)  \wh{\chi}\da_{[2]0}(\vec{z}\ppr)
$$
$$
\left(e^{-i\phi_{[2]/2}}\sin\left(\frac{\theta_{[2]}}{2}\right)\wh{\phi}\da_{[1]1}(\vec{v}\ppr)-
e^{i\phi_{[2]/2}}\cos\left(\frac{\theta_{[2]}}{2}\right)\wh{\phi}\da_{[1]2}(\vec{v}\ppr)\right)
$$
$$
\int d^3 \vec{b}_{(1)} d^3 \vec{a}_{(1)}    f_{[2]}(\vec{z}\ppr{(1)}, \vec{a}{(1)})  
$$
\be
G^{\cS[2]\ast}(\vec{a}_{(1)}-\vec{b}_{(1)},t_1-t_0) 
G^{\cS[2]}(\vec{a}_{(1)}-\vec{b}_{(0)},t_1-t_0)
\wh{\phi}\da_{\vec{n}[2],[2],1}(\vec{b}_{(1)})|0\ra. \label{Rpsi2b}
\ee
\xxx{Rpsi2b}
\yyy{b-1 p. OEFT 1648}
Doing the integration over $\vec{b}_0$\/  using the  time-dependent wavepacket (\ref{psixt}) relevant here, i.e.,
\be
\psi_g^{\cS[2]}(\vec{a}_{(1)},t_1)=\int d^3 \vec{b}_{(0)} 
G^{\cS[2]}(\vec{a}_{(1)}-\vec{b}_{(0)},t_1-t_0)
\psi_g^{\cS[2]}(\vec{b}_{(0)}),\label{psix2t}
\ee
\xxx{psix2t}
\yyy{b-1, p. OEFT-1649}
(\ref{Rpsi2b}) becomes
$$
\wh{R}_{[2]}(\wh{z}\ppr_{(1)})|\psi_{in}\ra
$$
$$
=\frac{1}{\sqrt{2}}\int d^3\vec{x}\ppr d^3\vec{y}\ppr d^3\vec{z}\ppr d^3\vec{v}\ppr  
\; \psi_g^{\cC}(\vec {x}\ppr) \psi_g^{\cO[1]}(\vec {y}\ppr) \psi_g^{\cO[2]}(\vec {z}\ppr) \psi_g^{\cS[1]}(\vec{v}\ppr)
$$
$$
\wh{\xi}\da_0(\vec{x})\ppr \wh{\chi}\da_{[1]0}(\vec{y}\ppr)  \wh{\chi}\da_{[2]0}(\vec{z}\ppr)
$$
$$
\left(e^{-i\phi_{[2]/2}}\sin\left(\frac{\theta_{[2]}}{2}\right)\wh{\phi}\da_{[1]1}(\vec{v}\ppr)-
e^{i\phi_{[2]/2}}\cos\left(\frac{\theta_{[2]}}{2}\right)\wh{\phi}\da_{[1]2}(\vec{v}\ppr)\right)
$$
$$
\int d^3 \vec{b}_{(1)} d^3 \vec{a}_{(1)}    f_{[2]}(\vec{z}\ppr_{(1)}, \vec{a}_{(1)})  
$$
\be
G^{\cS[2]\ast}(\vec{a}_{(1)}-\vec{b}_{(1)},t_1-t_0) 
\psi_g^{\cS[2]}(\vec{a}_{(1)},t_1)
\wh{\phi}\da_{\vec{n}[2],[2],1}(\vec{b}_{(1)})|0\ra. \label{Rpsi2b2}
\ee
\xxx{Rpsi2b2}
We can now apply an instance of the MN limit formula (\ref{MNtrick}), i.e., 
\be
f_{[2]}(\vec{z}\ppr_{(1)}, \vec{a}_{(1)})\psi_g^{\cS[2]}(\vec{a}_{(1)},t_1) = 
f_{[2]}(\vec{z}\ppr_{(1)}, \vec{x}_{\cS[2]}(t_1))\psi_g^{\cS[2]}(\vec{a}_{(1)},t_1)
\ee
(we will no longer explicitly note that we are using the MN limit) so
$$
\wh{R}_{[2]}(\wh{z}\ppr_{(1)})|\psi_{in}\ra
$$
$$
=\frac{1}{\sqrt{2}}\int d^3\vec{x}\ppr d^3\vec{y}\ppr d^3\vec{z}\ppr d^3\vec{v}\ppr  
\; \psi_g^{\cC}(\vec {x}\ppr) \psi_g^{\cO[1]}(\vec {y}\ppr) \psi_g^{\cO[2]}(\vec {z}\ppr) \psi_g^{\cS[1]}(\vec{v}\ppr)
$$
$$
\wh{\xi}\da_0(\vec{x})\ppr \wh{\chi}\da_{[1]0}(\vec{y}\ppr)  \wh{\chi}\da_{[2]0}(\vec{z}\ppr)
$$
$$
\left(e^{-i\phi_{[2]/2}}\sin\left(\frac{\theta_{[2]}}{2}\right)\wh{\phi}\da_{[1]1}(\vec{v}\ppr)-
e^{i\phi_{[2]/2}}\cos\left(\frac{\theta_{[2]}}{2}\right)\wh{\phi}\da_{[1]2}(\vec{v}\ppr)\right)
$$
$$
f_{[2]}(\vec{z}\ppr_{(1)}, \vec{x}_{\cS[2]}(t_1))\int d^3 \vec{b}_{(1)} d^3 \vec{a}_{(1)}    
$$
\be
G^{\cS[2]\ast}(\vec{a}_{(1)}-\vec{b}_{(1)},t_1-t_0) 
\psi_g^{\cS[2]}(\vec{a}_{(1)},t_1)
\wh{\phi}\da_{\vec{n}[2],[2],1}(\vec{b}_{(1)})|0\ra. \label{Rpsi2bb}
\ee
\xxx{Rpsi2bb}
Using (\ref{psix2t}) ``in reverse'' to express  the time-dependent wavepacket as the convolution of a Green's function and time-independent Gaussian wavepacket,  then employing the Green's function relation (\ref{GstarGdelta}) (note that the Green's functions are even in the first argument), and, finally, premultiplying by $\wh{\chi}_{[2]0}(\vec{p}\ppr_{(1)})$\/, gives
$$
\wh{\chi}_{[2]0}(\vec{p}\ppr_{(1)})\wh{R}_{[2]}(\wh{z}\ppr_{(1)})|\psi_{in}\ra
$$
$$
=\frac{1}{\sqrt{2}}\int d^3\vec{x}\ppr d^3\vec{y}\ppr d^3\vec{v}\ppr
\psi_g^{\cC}(\vec {x}\ppr) \psi_g^{\cO[1]}(\vec {y}\ppr) \psi_g^{\cO[2]}(\vec {p}\ppr_{(1)}) \psi_g^{\cS[1]}(\vec {v}\ppr)
$$
$$
\wh{\xi}\da_0(\vec{x}\ppr) \wh{\chi}\da_{[1]0}(\vec{y}\ppr)  
$$
$$
\left(e^{-i\phi_{[2]/2}}\sin\left(\frac{\theta_{[2]}}{2}\right)\wh{\phi}\da_{[1]1}(\vec{v}\ppr)-
e^{i\phi_{[2]/2}}\cos\left(\frac{\theta_{[2]}}{2}\right)\wh{\phi}\da_{[1]2}(\vec{v}\ppr)\right)
$$
\be 
f_{[2]}(\vec{z}\ppr_{(1)}, \vec{x}_{\cS[2]}(t_1))  
\int d^3 \vec{b}_{(1)} \psi^{\cS[2]}_g(\vec{b}_{(1)})
\wh{\phi}\da_{\vec{n}[2],[2],1}(\vec{b}_{(1)})|0\ra. \label{Rpsi2c}
\ee
\xxx{Rpsi2c}
\yyy{b-1 p. OEFT 1651}
\zzz{\color{red}\bf Sun Sept 20 4:15pm, START HERE with ``compressed'' version of what's already in LaTex (include Omega and f-tilde defs) to get to b1 p. 1725  (i.e. leave out intermediate results for ``stack 1'') , then  try for compressed exposition all the way from there to obtaining base case partial vector. After that: Review partial vector induction notes, see if necessary to do partial vector 1 to get the thing used in the notes for induction or if should be done as a stand-alone. Then induction. Then correlation. Then complementary probability calculation.}

Continuing in this manner, and defining  
\be
\Theta=e^{i\phi_{[1]}/2-i\phi_{[2]}/2}\cos\left(\frac{\theta_{[1]}}{2}\right)\sin\left(\frac{\theta_{[2]}}{2}\right)
-e^{-i\phi_{[1]}/2+i\phi_{[2]}/2}\sin\left(\frac{\theta_{[1]}}{2}\right)\cos\left(\frac{\theta_{[2]}}{2}\right),\label{Theta}
\ee
\xxx{Theta}
\yyy{b1 p. OEFT-1829 }
we obtain the first term on the right-hand side of (\ref{Gammapsiexp}):
$$
\wh{\chi}\da_{[1]0}(\vec{s}\pr_{(1)})\wh{R}_{[1]}(\vec{y}\pr_{(1)})\wh{\chi}_{[1]0}(\vec{s}\ppr_{(1)})\wh{R}_{[1]}(\vec{y}\ppr_{(1)})
\wh{\chi}\da_{[2]0}(\vec{p}\pr_{(1)})\wh{R}_{[2]}(\vec{z}\pr_{(1)})\wh{\chi}_{[2]0}(\vec{p}\ppr_{(1)})\wh{R}_{[2]}(\vec{z}\ppr_{(1)})|\psi_{in}\ra
$$
$$
=\frac{\Theta}{\sqrt{2}}\int d^3\vec{x}\ppr d^3 \vec{b}\pr_{(1)}d^3 \vec{b}_{(1)}
\psi_g^{\cC}(\vec {x}\ppr) \psi_g^{\cO[1]}(\vec {s}\ppr_{(1)}) \psi_g^{\cO[2]}(\vec {p}\ppr_{(1)}) 
\psi_g^{\cS[1]}(\vec {b}_{(1)})
\psi_g^{\cS[2]}(\vec {b}\pr_{(1)})
$$
$$
f_{[2]}(\vec{z}\ppr_{(1)}, \vec{x}_{\cS[2]}(t_1))  f_{[2]}(\vec{z}\pr_{(1)}, \vec{x}_{\cS[2]}(t_1)) 
f_{[1]}(\vec{y}\ppr_{(1)}, \vec{x}_{\cS[1]}(t_1)) f_{[1]}(\vec{y}\pr_{(1)}, \vec{x}_{\cS[1]}(t_1)) 
$$
\be
\wh{\xi}\da_0(\vec{x}\ppr) 
\wh{\chi}\da_{[1]0}(\vec{s}\pr_{(1)}) 
\wh{\chi}\da_{[2]0}(\vec{p}\pr_{(1)})
\wh{\phi}\da_{\vec{n}[1],[1],1}(\vec{b}_{(1)})\wh{\phi}\da_{\vec{n}[2],[2],1}(\vec{b}\pr_{(1)})
|0\ra. \label{chiRchiRchiR}
\ee
\xxx{chiRchiRchiRchiR}
\yyy{b2 p. OEFT-1846}
The other three terms on the right-hand side of (\ref{Gammapsiexp}) are obtained similarly.  

Using (\ref{Gammapsiexp}) in conjunction with (\ref{partvecbasecase}), (\ref{Upsilonpsiin}), (\ref{alphadef}) and (\ref{gammadef}) (the last two with the subscript $(j)$\/ set equal to (1)),  and defining
\be
\wti{f}_{[p]}(\vec{x},\vec{y})=1-f_{[p]}(\vec{x},\vec{y}), \label{ftildedef}
\ee
\xxx{ftildedef}
\yyy{b2, p. OEFT-1461}
we obtain
$$
|\xi_1(\vec{x},t_{[4,5]}), \psi_{in}; 0\ra \hspace*{5.1in}
$$
$$
=\int d^3 \vec{y} \; G^{\cC}(\vec{x}-\vec{y},t_{[4,5]}-t_4) \int d^3\vec{z}\pr
G^{\cC}(\vec{y}-\vec{z}\pr,t_3-y_0) \wh{\xi}_0(\vec{z}\pr)
$$
$$
\left(\frac{\pi}{2}\right)\int d^3 \vec{y}_{(1)} d^3\vec{z}_{(1)} d^3 \vec{y}\pr_{(1)} d^3 \vec{y}\ppr_{(1)}
d^3 \vec{z}\pr_{(1)} d^3 \vec{z}\ppr_{(1)}   d^3 \vec{s}\pr_{(1)} d^3 \vec{s}\ppr_{(1)}       
d^3 \vec{p}\pr_{(1)} d^3 \vec{p}\ppr_{(1)}
$$
$$
f^{\cC}(\vec{y},\vec{y}_{(1)})f^{\cC}(\vec{y},\vec{z}_{(1)}) \hfill
$$
$$
G^{\cO[1]\ast}(\vec{y}_{(1)}-\vec{y}\pr_{(1)},t_3-t_2)G^{\cO[1]\ast}(\vec{y}\pr_{(1)}-\vec{s}\pr_{(1)},t_1-t_0)
$$
$$
G^{\cO[1]}(\vec{y}_{(1)}-\vec{y}\ppr_{(1)},t_3-t_2)G^{\cO[1]}(\vec{y}\ppr_{(1)}-\vec{s}\ppr_{(1)},t_1-t_0)
$$
$$
G^{\cO[2]\ast}(\vec{z}_{(1)}-\vec{z}\pr_{(1)},t_3-t_2)G^{\cO[2]\ast}(\vec{z}\pr_{(1)}-\vec{p}\pr_{(1)},t_1-t_0)
$$
$$
G^{\cO[2]}(\vec{z}_{(1)}-\vec{z}\ppr_{(1)},t_3-t_2)G^{\cO[2]}(\vec{z}\ppr_{(1)}-\vec{p}\ppr_{(1)},t_1-t_0)
$$
$$
\frac{\Theta}{\sqrt{2}}\int d^3 \vec{x}\ppr d^3 \vec{b}_{(1)}   d^3 \vec{b}\pr_{(1)}   
\psi^{\cC}_g(\vec{x}\ppr)\psi^{\cO[1]}_g(\vec{s}\ppr_{(1)})\psi^{\cO[2]}_g(\vec{p}\ppr_{(1)})
\psi^{\cS[1]}_g(\vec{b}_{(1)})\psi^{\cS[2]}_g(\vec{b}\pr_{(1)})
$$
$$
f_{[2]}(\vec{z}\ppr_{(1)},\vec{x}_{\cS[2]}(t_1))  f_{[1]}(\vec{y}\ppr_{(1)},\vec{x}_{\cS[1]}(t_1))
$$
$$
\left[
f_{[2]}(\vec{z}\pr_{(1)},\vec{x}_{\cS[2]}(t_1))f_{[1]}(\vec{y}\pr_{(1)},\vec{x}_{\cS[1]}(t_1))
\chi\da_{[1]0}(\vec{s}\pr_{(1)})\chi\da_{[2]0}(\vec{p}\pr_{(1)})\right.
$$
$$
+f_{[2]}(\vec{z}\pr_{(1)},\vec{x}_{\cS[2]}(t_1))\wti{f}_{[1]}(\vec{y}\pr_{(1)},\vec{x}_{\cS[1]}(t_1))
\chi\da_{[1]1}(\vec{s}\pr_{(1)})\chi\da_{[2]0}(\vec{p}\pr_{(1)})
$$
$$
+\wti{f}_{[2]}(\vec{z}\pr_{(1)},\vec{x}_{\cS[2]}(t_1))f_{[1]}(\vec{y}\pr_{(1)},\vec{x}_{\cS[1]}(t_1))
\chi\da_{[1]0}(\vec{s}\pr_{(1)})\chi\da_{[2]1}(\vec{p}\pr_{(1)}
$$
$$
\left.+\wti{f}_{[2]}(\vec{z}\pr_{(1)},\vec{x}_{\cS[2]}(t_1))\wti{f}_{[1]}(\vec{y}\pr_{(1)},\vec{x}_{\cS[1]}(t_1))
\chi\da_{[1]1}(\vec{s}\pr_{(1)})\chi\da_{[2]1})(\vec{p}\pr_{(1)}))\right]
$$
\be
\wh{\xi}\da_0(\vec{x}\ppr) \wh{\phi}\da_{\vec{n}_{[1],[1],1}}(\vec{b}_{(1)})
\wh{\phi}\da_{\vec{n}_{[2],[2],1}}(\vec{b}\pr_{(1)})|0\ra \label{basecasealmost}
\ee
\xxx{basecasealmost}
\yyy{b1 p. OEFT 1725} 

To proceed from here we continue to make repeated use of the time-dependent wavepacket definition (\ref{psixt}), the MN limit formula (\ref{MNtrick}), and the Green's function relations (\ref{GstarGdelta}) and (\ref{Gcombo}).  Use of the Green's function combination formula (\ref{Gcombo}) requires application the LIS/SIT limits (\ref{sudlim12}), (\ref{sudlim34}), i.e., $t_2=t_1$\/,  $t_4=t_3$\/.  Because the trajectories  satisfy (\ref{alignt1}) and (\ref{alignt3}), the $f_{[p]}$\/'s (\ref{fpxy}) and $f^{\cC}$\/'s (\ref{fCxy})  in (\ref{basecasealmost}) turn out to be  equal to unity and the $\wti{f}_{[p]}$\/'s (\ref{ftildedef}) equal to zero.

\zzz{\color{red}\bf /Go from b1 p.OEFT-1726 to final base case partial vector below, see if above description is accurate and sufficiently complete. It is.}

The final expression for the base case partial vector is
\bea
|\xi_1(\vec{x},t_{[4,5]}), \psi_{in}; 0\ra 
&=&\frac{\pi}{2}\frac{\Theta}{\sqrt{2}}\;\psi^{\cC}_g(\vec{x},t_{[4,5]})\nonumber\\
&&
\int d^3 \vec{s}\pr_{(1)} d^3 \vec{p}\pr_{(1)} d^3\vec{b}\pr  d^3\vec{b} \nonumber\\
&&\psi_g^{\cO[1]}(\vec{s}\pr_{(1)})\psi_g^{\cO[2]}(\vec{p}\pr_{(1)})
\psi_g^{\cS[1]}(\vec{b}\pr) \psi_g^{\cS[2]}(\vec{b})\nonumber\\
&&\wh{\chi}\da_{[1]0}(\vec{s}\pr_{(1)})\wh{\chi}\da_{[2]0}(\vec{p}\pr_{(1)})
\wh{\phi}\da_{\vec{n}[1][1]1}(\vec{b}\pr)\wh{\phi}\da_{\vec{n}[2][2]1}(\vec{b})|0\ra.
\label{partialbasecasefinal}
\eea
\xxx{partialbasecasefinal}
\yyy{b.1 p.OEFT 1323, b. 1p. OEFT 1733}

\subsection{Partial vector induction}
\label{PVinduction}
\xxx{PVinduction}

\zzz{\color{red}\bf /First succession rule from pp. 1139, 1330-1333. Then n=1 pv pp. 1566-1605. Using this and n=0 pv make ansatz, prove pp. 1505-1609 (also using succession rule.}

To obtain the partial vectors for $n > 0$\/ we will require the succession rule relating the $(n+1)^{st}$\/  partial vector to the $n^{th}$\/. $\wh{\Upsilon}_{(j)}$\/ contains no factors of $\wh{\xi}\da_0$\/, so in (\ref{partvecdef}) we can move $\wh{\xi}_0(\vec{x}\pr)$\/ to the right past an even number of factors with which it anticommutes to obtain \zzz{\color{red}\bf /now put in b-2, b-1 p. 1330}
$$
|\xi_1(\vec{x},t_{[4,5]}),\psi_{in};n\ra = \int d^3\vec{y}\;G^{\cC}(\vec{x}-\vec{y},t_{[4,5]}-t_4)
\int d^3\vec{z}\pr\;G^{\cC}(\vec{y}-\vec{z}\pr,t_3-t_0)\psi^{\cC}_g(\vec{z}\pr)
$$
\be
\frac{(-1)^n}{(2n+1)!}\left(\frac{\pi}{2}\right)^{2n+1}\prod_{(j)=1}^{2n+1}\left(\wh{\Upsilon}_{(j)}(\vec{y})\right)|\psi\pr_{in}\ra,
\label{partvec2}
\ee
\xxx{partvec2}
\yyy{b-2 p. OEFT 1330}
where
\bea
|\psi\pr_{in}\ra&=&\frac{1}{\sqrt{2}} \int d^3 \vec{y}\ppr \; d^3 \vec{z}\ppr \; d^3 \vec{v}\ppr \; d^3 \vec{w}\ppr \;
\psi^{\cO[1]}_g(\vec{y}\ppr) \; \psi^{\cO[2]}_g(\vec{z}\ppr) \; \psi^{\cS[1]}_g(\vec{v}\ppr) \; \psi^{\cS[2]}_g(\vec{w}\ppr) \nonumber\\
&&\wh{\chi}\da_{[1]0}(\vec{y}\ppr)\;\wh{\chi}\da_{[2]0}(\vec{z}\ppr)
\left(\wh{\phi}\da_{[1]1}(\vec{v}\ppr)\;\wh{\phi}\da_{[2]2}(\vec{w}\ppr)-\wh{\phi}\da_{[1]2}(\vec{v}\ppr)\;\wh{\phi}\da_{[2]1}(\vec{w}\ppr)\right)|0\ra.
\label{psiEPRBinpr}
\eea
\xxx{psiEPRBinpr}
\yyy{b-1 p. OEFT1330}
Employing in a by-now familiar manner  the time-dependent wavepacket formula (\ref{psixt}), the LIS/SIT limit (\ref{sudlim34}), the MN limit formula (\ref{MNtrick}) and the Green's function combination formula (\ref{Gcombo}),
we obtain
\be
|\xi_1(\vec{x},t_{[4,5]}),\psi_{in};n\ra = \psi^{\cC}_g(\vec{x},t_{[4,5]})
\frac{(-1)^n}{(2n+1)!}\left(\frac{\pi}{2}\right)^{2n+1}\prod_{(j)=1}^{2n+1}\left(\wh{\Upsilon}_{(j)}(\vec{x}_{\cC}(t_4))\right)|\psi\pr_{in}\ra,
\label{partvec2}
\ee
\xxx{partvec2}
\yyy{b-1 p. OEFT 1332}
from which we derive the succession rule
\be|\xi_1(\vec{x},t_{[4,5]}),\psi_{in};n+1\ra = 
\frac{-1}{(2n+2)(2n+3)}\left(\frac{\pi}{2}\right)^2\prod_{(j)=1}^2\left(\wh{\Upsilon}_{(j)}(\vec{x}_{\cC}(t_4))\right)
|\xi_1(\vec{x},t_{[4,5]}),\psi_{in};n\ra.
\label{partvecsuccession}
\ee
\xxx{partvecsuccession}
\yyy{b1 p. OEFT 1333}

We already have the base case (\ref{partialbasecasefinal}) for the partial vectors, so we now  need to propose a hypothesis for the form of the remaining partial vectors and then prove its correctness using the base case and the succession rule.  To motivate the hypothesis 
we compute the $n=1$\/ case; using (\ref{partialbasecasefinal}) and 
(\ref{partvecsuccession}) with $n=0$\/, 
\bea
|\xi_1(\vec{x},t_{[4,5]}), \psi_{in}; 1\ra 
&=&-\frac{1}{6}\left(\frac{\pi}{2}\right)^3\frac{\Theta}{\sqrt{2}}\;\psi^{\cC}_g(\vec{x},t_{[4,5]})\nonumber\\
&&
\int d^3 \vec{s}\pr_{(1)} d^3 \vec{p}\pr_{(1)} d^3\vec{b}\pr  d^3\vec{b} \nonumber\\
&&\psi_g^{\cO[1]}(\vec{s}\pr_{(1)})\psi_g^{\cO[2]}(\vec{p}\pr_{(1)})
\psi_g^{\cS[1]}(\vec{b}\pr) \psi_g^{\cS[2]}(\vec{b})\nonumber\\
&&
\prod_{(j)=1}^2\wh{\Upsilon}_{(j)}(\vec{x}_{\cC}(t_4))\wh{\chi}\da_{[1]0}(\vec{s}\pr_{(1)})\wh{\chi}\da_{[2]0}(\vec{p}\pr_{(1)})
\wh{\phi}\da_{\vec{n}[1][1]1}(\vec{b}\pr)\wh{\phi}\da_{\vec{n}[2][2]1}(\vec{b})|0\ra.\nonumber\\
&&
\label{partialbasecasen1start}
\eea
\xxx{partialbasecasen1start}
\yyy{b.1 p.OEFT 1571}
Here and below we require the action of $\wh{\Upsilon}$\/ on the factor to its right in (\ref{partialbasecasen1start}). This can be calculated in way  similar  to the calculation of the action of $\wh{\Upsilon}$\/ on $|\psi_{in}\ra$\/ starting in (\ref{partvecbasecase}). The result is
$$
\hspace*{-2in}\int d^3 \vec{s}\pr_{(1)} d^3 \vec{p}\pr_{(1)} d^3\vec{b}\pr  d^3\vec{b} \; 
\psi_g^{\cO[1]}(\vec{s}\pr_{(1)})\psi_g^{\cO[2]}(\vec{p}\pr_{(1)})
\psi_g^{\cS[1]}(\vec{b}\pr) \psi_g^{\cS[2]}(\vec{b})
$$
$$
\hspace*{2in}\wh{\Upsilon}(\vec{x}_{\cC}(t_4))\wh{\chi}\da_{[1]0}(\vec{s}\pr_{(1)})\wh{\chi}\da_{[2]0}(\vec{p}\pr_{(1)})
\wh{\phi}\da_{\vec{n}[1][1]1}(\vec{b}\pr)\wh{\phi}\da_{\vec{n}[2][2]1}(\vec{b})|0\ra
$$
$$
\hspace*{-2in}=\int d^3 \vec{s}\pr_{(1)} d^3 \vec{p}\pr_{(1)} d^3\vec{b}\pr  d^3\vec{b} 
\psi_g^{\cO[1]}(\vec{s}\pr_{(1)})\psi_g^{\cO[2]}(\vec{p}\pr_{(1)})
\psi_g^{\cS[1]}(\vec{b}\pr) \psi_g^{\cS[2]}(\vec{b})
$$
\be 
\hspace*{2in}\wh{\chi}\da_{[1]0}(\vec{s}\pr_{(1)})\wh{\chi}\da_{[2]0}(\vec{p}\pr_{(1)})
\wh{\phi}\da_{\vec{n}[1][1]1}(\vec{b}\pr)\wh{\phi}\da_{\vec{n}[2][2]1}(\vec{b})|0\ra,
\label{partialbasecasen1intermediate}
\ee 
\xxx{partialbasecasen1intermediate}
\yyy{b.1 p.OEFT 1601}
so 
\bea
|\xi_1(\vec{x},t_{[4,5]}), \psi_{in}; 1\ra 
&=&-\frac{1}{6}\left(\frac{\pi}{2}\right)^3\frac{\Theta}{\sqrt{2}}\;\psi^{\cC}_g(\vec{x},t_{[4,5]})\nonumber\\
&&
\int d^3 \vec{s}\pr_{(1)} d^3 \vec{p}\pr_{(1)} d^3\vec{b}\pr  d^3\vec{b} \nonumber\\
&&\psi_g^{\cO[1]}(\vec{s}\pr_{(1)})\psi_g^{\cO[2]}(\vec{p}\pr_{(1)})
\psi_g^{\cS[1]}(\vec{b}\pr) \psi_g^{\cS[2]}(\vec{b})\nonumber\\
&&\wh{\chi}\da_{[1]0}(\vec{s}\pr_{(1)})\wh{\chi}\da_{[2]0}(\vec{p}\pr_{(1)})
\wh{\phi}\da_{\vec{n}[1][1]1}(\vec{b}\pr)\wh{\phi}\da_{\vec{n}[2][2]1}(\vec{b})|0\ra.
\label{partialbasecasen1final}
\eea
\xxx{partialbasecasen1final}
\yyy{b.1 p.OEFT 1605}

This and (\ref{partialbasecasefinal}) suggest the induction hypothesis
\bea
|\xi(\vec{x},t_{[4,5]}),\psi_{in}; n\ra_{hyp.} 
&=&
\frac{(-1)^n}{(2n+1)!}\left(\frac{\pi}{2}\right)^{2n+1}
\frac{\Theta}{\sqrt{2}}\;\psi^{\cC}_g(\vec{x},t_{[4,5]})\nonumber\\
&&
\int d^3 \vec{s}\pr_{(1)} d^3 \vec{p}\pr_{(1)} d^3\vec{b}\pr  d^3\vec{b} \nonumber\\
&&\psi_g^{\cO[1]}(\vec{s}\pr_{(1)})\psi_g^{\cO[2]}(\vec{p}\pr_{(1)})
\psi_g^{\cS[1]}(\vec{b}\pr) \psi_g^{\cS[2]}(\vec{b})\nonumber\\
&&\wh{\chi}\da_{[1]0}(\vec{s}\pr_{(1)})\wh{\chi}\da_{[2]0}(\vec{p}\pr_{(1)})
\wh{\phi}\da_{\vec{n}[1][1]1}(\vec{b}\pr)\wh{\phi}\da_{\vec{n}[2][2]1}(\vec{b})|0\ra.
\label{PVhyp}
\eea
\xxx{PVhyp}
\yyy{b.1 p.OEFT 1606}
If for some $k$\/
\be
|\xi_1(\vec{x},t_{[4,5]}),\psi_{in};k\ra=|\xi(\vec{x},t_{[4,5]}),\psi_{in}; k\ra_{hyp.},
\label{PVindstart}
\ee
\xxx{PVindstart}
\yyy{b. 1 p. OEFT-1607}
the succession rule (\ref{partvecsuccession}) gives
\be
|\xi_1(\vec{x},t_{[4,5]}),\psi_{in};k+1\ra=\frac{-1}{(2n+2)(2n+3)}\left(\frac{\pi}{2}\right)^2\prod_{(j)=1}^2\left(\wh{\Upsilon}_{(j)}(\vec{x}_{\cC}(t_4))\right)|\xi(\vec{x},t_{[4,5]}),\psi_{in}; n\ra_{hyp.}.
\label{PVindintermediate} 
\ee 
\xxx{PVindintermediate}\nonumber
\yyy{b. 2, l. 2,  p. OEFT 1607}\nonumber
Using (\ref{partialbasecasen1intermediate}) and (\ref{PVhyp}), this becomes
\be
|\xi_1(\vec{x},t_{[4,5]}),\psi_{in};k+1\ra=|\xi(\vec{x},t_{[4,5]}),\psi_{in}; k+1\ra_{hyp.}.
\label{PVindfinal}
\ee
\xxx{PVindfinal}\nonumber
\yyy{b1 p. OEFT 1609}

The induction hypothesis (\ref{PVhyp})  is thus proved and, since for $n=1$\/ the induction hypothesis agrees with the partial vector base case (\ref{partialbasecasefinal}), we conclude that
\bea
|\xi_1(\vec{x},t_{[4,5]}), \psi_{in}; n\ra&=&
\frac{(-1)^n}{(2n+1)!}\left(\frac{\pi}{2}\right)^{2n+1}
\frac{\Theta}{\sqrt{2}}\;\psi^{\cC}_g(\vec{x},t_{[4,5]})\nonumber\\
&&
\int d^3 \vec{s}\pr_{(1)} d^3 \vec{p}\pr_{(1)} d^3\vec{b}\pr  d^3\vec{b} \nonumber\\
&&\psi_g^{\cO[1]}(\vec{s}\pr_{(1)})\psi_g^{\cO[2]}(\vec{p}\pr_{(1)})
\psi_g^{\cS[1]}(\vec{b}\pr) \psi_g^{\cS[2]}(\vec{b})\nonumber\\
&&\wh{\chi}\da_{[1]0}(\vec{s}\pr_{(1)})\wh{\chi}\da_{[2]0}(\vec{p}\pr_{(1)})
\wh{\phi}\da_{\vec{n}[1][1]1}(\vec{b}\pr)\wh{\phi}\da_{\vec{n}[2][2]1}(\vec{b})|0\ra.
\label{partialvectornfinal}
\eea
\xxx{partialvectornfinal}
\yyy{b.3 p.OEFT 1609}

\subsection{Everett copy of comparator having detected coincident spin up detection, EPRB correlation}
\label{subsecEPRBcorr}
\xxx{subsecEPRBcorr}

To apply the interpretational rule  (\ref{IC1}) 
to determine the location of a comparator in state-of-awareness $i=1$\/ at a time subsequent to the time $t_4$\/ that the interaction with the observers is complete, as well as the associated probability, we see from (\ref{IC1}), (\ref{IC2}), (\ref{NCi}) and (\ref{tnm1n}) that we need
\be
\la \psi_{in}| \wh{\cN}^{\cC}_1(\vec{x},t_{[4,5]})|\psi_{in}\ra=\la \psi_{in}|\wh{\xi}\da_1(\vec{x},t_{[4,5]})\;
\wh{\xi}_1(\vec{x},t_{[4,5]})|\psi_{in}\ra.\label{C1probdens}
\ee
\xxx{C1probdens}
\yyy{Interpretational rule sec BIV, from OL}
Using (\ref{sumofpartials}),
\be
\la \psi_{in}|\wh{\xi}\da_1(\vec{x},t_{[4,5]})\;
\wh{\xi}_1(\vec{x},t_{[4,5]})|\psi_{in}\ra=\sum_{m,n=0}^\infty \la \xi_1(\vec{x},t_{[4,5]}),\psi_{in};m |
 \xi_1(\vec{x},t_{[4,5]}),\psi_{in};n  \ra.\label{C1probdenssumPV}
\ee
\xxx{C1probdenssumPV}
\yyy{b-2 p. OEFT 1610, b 4 p. OEFT 1611}
Using (\ref{ndef}), (\ref{psiytsq}), (\ref{Theta}) and (\ref{partialvectornfinal})
$$
\la \xi_1(\vec{x},t_{[4,5]}),\psi_{in};m |
 \xi_1(\vec{x},t_{[4,5]}),\psi_{in};n  \ra \hspace*{3in}
 $$
 \be
 =\frac{(-1)^m(-1)^n}{(2m+1)!(2n+1)!}
 \left(\frac{\pi}{2}\right)^{2m+1}\left(\frac{\pi}{2}\right)^{2n+1}\frac{1}{4}\left(1-\vec{n}_{[1]}\cdot\vec{n}_{[2]}\right)
 \delta^3(\vec{x}-\vec{x}_{\cC}(t_{4,5]}))\label{PVmPVn}
  \ee
  \xxx{PVmPVn}
  \yyy{b2 p. OEFT 1618, b1 p, OEFT 1619, b-1 p. OEFT 1213, b1,b2 p. 1829}
  Using (\ref{C1probdenssumPV}) and (\ref{PVmPVn}), (\ref{C1probdens}) becomes
  \be
  \la \psi_{in}| \wh{\cN}^{\cC}_1(\vec{x},t_{[4,5]})|\psi_{in}\ra=\frac{1}{4}\left(1-\vec{n}_{[1]}\cdot\vec{n}_{[2]}\right)
 \delta^3(\vec{x}-\vec{x}_{\cC}(t_{4,5]})) \label{C1probdensfinal}
 \ee 
 \xxx{C1probdensfinal}
 \yyy{b-1 p. OEFT 1618, bb 1,2 p. OEFT 1619, b2 p. 1611, (25) p. 10 BIV 12/3/26 NCi}
 
From (\ref{IC1}) and (\ref{C1probdensfinal}) we see that at time $t_{[4,5]}$\/ (i.e., subsequent to the time $t_4$\/) a comparator in state $i=1$\/ (i.e., one that has determined that both $\cO[1]$\/ and $\cO[2]$\/  have detected spin-up particles) is located at the position $\vec{x}_{\cC}(t_{[4,5]})$\/. The probability associated with this Everett copy of $\cC$\/  is, from  (\ref{IC2}) and (\ref{C1probdensfinal}),
\be
\cP_1^{\cC}(t_{[4,5]})= \frac{1}{4}\left(1-\vec{n}_{[1]}\cdot\vec{n}_{[2]}\right).\label{C1probfinal}
\ee
\xxx{C1probfinal}
\yyy{b-1 p. 1619}

 \subsection{Bell inequality violation} 
 \xxx{subsecBIV}
 
 Choose the analyzer axes $\vec{n}_{[1]}$\/ and $\vec{n}_{[2]}$\/ to both lie in the $x-y$\/ plane, i.e., 
 \be
 \theta_{[1]}=\theta_{[2]}=\frac{\pi}{2}. \label{analyzerorientation}
 \ee
 \xxx{analyzerorientation}
 \yyy{b2 p. OEFT 1735}
 Referring to $\cP_1^{\cC}(t_{[4,5]})$\/ in the case that (\ref{analyzerorientation}) is satisfied as
 $\cP_1^{\cC-B}(t_{[4,5]},\phi_{[1]},\phi_{[2]})$\/, we have, from  (\ref{C1probfinal}) and (\ref{analyzerorientation}), 
 \be
 \cP_1^{\cC-B}(t_{[4,5]},\phi_{[1]},\phi_{[2]})=\frac{1}{2}\left(\sin\frac{\phi_{[1]}-\phi_{[2]}}{2}\right)^2.\label{C1Bprobfinal} 
 \ee
 \xxx{C1Bprobfinal} 
 \yyy{b-1 p. OEFT 1736}

 This probability violates Bell inequalities. For example, 
%
%
 the Bell inequality \cite[p. 148, eq. (8)]{BellBertlmann}
 \be
 \cP_1^{\cC-B}(t_{[4,5]},0,\frac{\pi}{4}) +\cP_1^{\cC-B}(t_{[4,5]},\frac{\pi}{4},\frac{\pi}{2}) \ge
 \cP_1^{\cC-B}(t_{[4,5]},0,\frac{\pi}{2}) \label{BIfromBertlmann}
 \ee 
 \xxx{BIfromBertlmann}
 \yyy{ Put C1Bprobfinal in next to last inequality p. 149 Bertl 2nd ed, see also (4) p. 146}
is not satisfied, since, using (\ref{C1Bprobfinal}), it amounts to the false statement
 \be
 0.1464 \ge 0.25. \label{bellviolated}
 \ee
 \xxx{bellviolated}
 \yyy{ b-1 p. OEFT 1737}
 Another Bell inequality \cite[pp. 266-267]{Faris95} 
 states that the probability  (\ref{C1Bprobfinal})
 should satisfy
 \be
 \cP_1^{\cC-B}(t_{[4,5]},0,\frac{2\pi}{3}) +\cP_1^{\cC-B}(t_{[4,5]},\frac{2\pi}{3},\frac{4\pi}{3}) +
 \cP_1^{\cC-B}(t_{[4,5]},\frac{4\pi}{3},0) \le 1.\label{BIfromFaris}
 \ee 
 \xxx{BIfromFaris, (4) ``Locality\ldots'' 2001}
 \yyy{ b1 p. OEFT 1738}
 Use of (\ref{C1Bprobfinal}) shows that this is also violated, since it is not true that
 \be
 \frac{9}{8} \le 1.
 \label{FarisBellviolated} \ee 
 \xxx{FarisBellviolated}
 \yyy{b1 p. OEFT  1738, (5), (69), ``Locality\ldots'' 2001} 
 
 \subsection{Everett copy of comparator not having detected coincident spin up detection, nondetection probability}

To compute the probability 
$\cP_0^{\cC}(t_{[4,5]})$\/ that $\cC$\/ is in state of awareness $i=0$\/ (ready state) subsequent to interaction with 
$\cO[1]$\/ and $\cO[2]$\/ 
we will need $\wh{\xi}_0(\vec{x},t_{[4,5})|\psi_{in}\ra$\/ which, from (\ref{psiEPRBin}) and (\ref{xixt45}), can be written as 
\bea
\wh{\xi}_0(\vec{x},t_{[4,5]})|\psi_{in}\ra &=& \int d^3\vec{y}d^3\vec{z}\pr G^\cC(\vec{x}-\vec{y},t_{[4,5]}-t_4)G^\cC(\vec{y}-\vec{z}\pr,t_3-t_0)\wh{\xi}_0(\vec{z}\pr)|\psi_{in}\ra\nonumber\\
&&+\sum_{n=1}^\infty |\xi_0(\vec{x},t_{[4,5]}),\psi_{in};n\ra,
\label{xi0psiin}
\eea
\xxx{xi0psiin}
\yyy{b2 p. OEFT 1740}
where the $n^{th}$\/ nondetection partial vector, $n=1,2,\ldots,$\/ is
\bea
|\xi_0(\vec{x},t_{[4,5]}),\psi_{in};n\ra&=&
\int d^3\vec{y}d^3\vec{z}\pr G^\cC(\vec{x}-\vec{y},t_{[4,5]}-t_4)G^\cC(\vec{y}-\vec{z}\pr,t_3-t_0)\wh{\xi}_0(\vec{z}\pr)
\nonumber\\
&& \frac{(-1)^n}{(2n)!}\left(\frac{\pi}{2}\right)^{2n}\prod_{(j)=1}^{2n}\wh{\Upsilon}_{(j)} (\vec{y})|\psi_{in}\ra.
\label{ndpvn}
\eea
\xxx{ndpvn}
\yyy{b-1 p. OEFT 1742}

We can evaluate this following the approach by which (\ref{partialvectornfinal}) was obtained from (\ref{partvecdef}). 
The base case is 
\be
|\xi_0(\vec{x},t_{[4,5]}),\psi_{in};1\ra=\left(\frac{-1}{2}\right)\left(\frac{\pi}{2}\right)^2  \frac{\Theta}{\sqrt{2}}
\psi_g^\cC(\vec{x},t_{[4,5]})|\psi_0\ra
\label{basecasenondetectpartialvector}
\ee
\xxx{basecasenondetectpartialvector}
\yyy{b. 2 p. OEFT-1782}
where 
$$
|\psi_0\ra=\int d^3\vec{s}_{(1)}\pr d^3\vec{p}_{(1)}\pr  d^3\vec{b}_{(1)} d^3\vec{b}_{(1)}\pr
\psi_g^{\cO[1]}(\vec{s}_{(1)}\pr) \psi_g^{\cO[2]}(\vec{p}_{(1)}\pr) 
\psi_g^{\cS[1]}(\vec{b}_{(1)}) \psi_g^{\cS[2]}(\vec{b}_{(1)}\pr)
$$
\be
\wh{\chi}^\dag_{[1]0} (\vec{s}_{(1)}\pr) \wh{\chi}^\dag_{[2]0} (\vec{p}_{(1)}\pr) 
\wh{\phi}^\dag_{\vec{n}[1],[1],1} (\vec{b}_{(1)})  \wh{\phi}^\dag_{\vec{n}[2],[2],1} (\vec{b}_{(1)}\pr)|0\ra,
\label{psi0}
 \ee
 \xxx{psi0}
 \yyy{b.-1 p. OEFT-1748}
 and the succession rule is 
\be
|\xi_0(\vec{x},t_{[4,5]}),\psi_{in};n+1\ra=\frac{-1}{(2n+2)(2n+1)}\left(\frac{\pi}{2}\right)^2
\wh{\Upsilon}(\vec{x}_\cC(t_4))^2  |\xi_0(\vec{x},t_{[4,5]}),\psi_{in};n\ra,
\label{nondetectionpartialvectorsuccessionrule}
\ee
\xxx{nondetectionpartialvectorsuccessionrule}
\yyy{b.1 p. OEFT-1783}
giving
\be
|\xi_0(\vec{x},t_{[4,5]}),\psi_{in};n\ra=\frac{(-1)^n}{(2n)!}\left(\frac{\pi}{2}\right)^{2n}  \frac{\Theta}{\sqrt{2}}
\psi_g^\cC(\vec{x},t_{[4,5]})|\psi_0\ra.\label{finalnondetectpartialvector}
\ee
\xxx{finalnondetectpartialvector}
\yyy{b2 p1784}

The first term on the RHS of (\ref{xi0psiin}) is
\be
\int d^3\vec{y}d^3\vec{z}\pr G^\cC(\vec{x}-\vec{y},t_{[4,5]}-t_4)G^\cC(\vec{y}-\vec{z}\pr,t_3-t_0)\wh{\xi}_0(\vec{z}\pr)|\psi_{in}\ra=\psi_g^\cC(\vec{x},t_{[4,5])} )|\psi\pr_{in}\ra,\label{firsttermxi0psiin}
\ee
\xxx{firsttermxi0psiin}
\yyy{b.1 p. OEFT-1743 with b-1 p. OEFT-1330}
so
\be
\wh{\xi}_0(\vec{x},t_{[4,5]})|\psi_{in}\ra=\psi_g^\cC(\vec{x},t_{[4,5]})
\left(|\psi\pr_{in}\ra-\frac{\Theta}{\sqrt{2}}|\psi_0\ra\right)
\label{xi0onpsiinfinal}
\ee
\xxx{xi0onpsiinfinal}
\yyy{b.2 p. OEFT-1751}
Using (\ref{NCi}), (\ref{psiytsq}), (\ref{Theta}), (\ref{psiEPRBinpr}), (\ref{psi0}) and (\ref{xi0onpsiinfinal}), 
\be
\la\psi_{in}|\cN_0^\cC(\vec{x},t_{[4,5]})|\psi_{in}\ra=\frac{1}{4}\left(3+\vec{n}_{[1]}\cdot\vec{n}_{[2]}\right)
\delta^3(\vec{x}-\vec{x}_\cC(t_{[4,5]})).
\label{finalprobdensityC0}
\ee
\xxx{finalprobdensityC0}
\yyy{b-1 p. OEFT1884}

From the interpretational rule (\ref{IC1}) we therefore conclude that, at any time $t_{[4,5]}$\/ subsequent to the encounter of the comparator 
with both observers, 
an Everett copy of the comparator 
still in the ready state (state of awareness $i=0$\/) exists at the location $\vec{x}_{\cC}(t_{[4,5]})$\/, in addition to the Everett copy of the comparator that has detected that both  observers 
have detected particles spin up (see Sec. \ref{subsecEPRBcorr}). Using (\ref{finalprobdensityC0}) and interpretational rule (\ref{IC2}), the probability associated with the former is
\be
P_0^\cC(t_{[4,5]}) = \frac{1}{4}\left(3+\vec{n}[1]\cdot\vec{n}[2]\right)
\label{nondetecprob}
\ee
\xxx{nondetecprob}
\yyy{b-1 p. OEFT-1885}
 so, correctly, 
 \be
 P_0^\cC(t_{[4,5]}) +  P_1^\cC(t_{[4,5]}) =1.
 \label{unitarity}
 \ee
 \xxx{unitarity}
 \yyy{b2 p. OEFT-1885}  
%
%
%
%
\section{Summary and discussion}
\label{SummaryDiscussion}
\xxx{SummaryDiscussion}

We have shown that a local nonperturbative nonrelativistic quantum-field-theoretic formalism\footnote{We again remind the reader that it is the underlying DH HP formalism with auxiliary fields that is local. The usual HP in which the actual calculation is done  here contains the nonlocal HP state vector, but the matrix elements computed are identical to the ones that would be obtained from the local formalism.} can yield EPRB correlations that violate Bell inequalities. The existence and locations, subsequent to measurement interaction, of Everett copies of observers that respond to spin-up detections of entangled particles along arbitrary axes, as well as Everett copies of a comparator that responds to coincident spin-up detection by the observers, are shown to follow from the interpretive rule and the mathematical formalism.

The calculation has made use of approximation techniques---the massive narrow-wave\-packet limit, the self-consistent sudden approximation, the large interaction strength/short interaction time limit---but has not made use of perturbation theory.  
Despite the approximations, the same 
result emerges for the EPRB correlation 
as obtained in a quantum-computational model (see, e.g., \cite[Sec.4.1.2]{Rubin01}). This is presumably due to the fact that the approximations employed relate to the spatial aspects  of quanta rather than the spin degrees of freedom.  The massive narrow-wavepacket limit forces the quanta to traverse narrow trajectories and, with the large interaction strength/short interaction time limit, forces them to interact in well-defined locations at well-defined times, all of which permits the use of the self-consistent sudden approximation to calculate time evolution. The spin degrees of freedom behave effectively like qubits in a quantum computational network.

Deutsch and Hayden \cite{DeutschHayden00} demonstrate the locality of information flow in quantum computational networks, i.e.,  systems  in which information is contained in qubits, two-state quantum degrees of freedom.\footnote{In \cite{DeutschHayden00}, as well as in subsequent work following this approach the qubits are generally grouped, following \cite{Gottesman}, into 2- or 3-tuples referred to as descriptors. See, e.g., \cite{HorsmanVedral07Dev, HorsmanVedral07Entanglement, Deutsch12, BedardCost21,BedardABC, BedardTeleport, TibauVidal22, Bedard25, Kuypers26}.}    Unlike QFT, the formalism describing the dynamics of the qubits does not include  degrees of freedom corresponding to spatial location, so flow of information from one place to another is not present in the mathematical formalism but only in the verbal description of the system.  

The DH analysis of locality in quantum computational networks reveals the mechanism, locally inaccessible information encoded in HP operators transformed by measurement interaction, by which quantum theory produces correlations  of distant measurements on entangled systems.  It has been successfully applied to phenomena in addition to  EPRB  \cite{Bedard25} including quantum teleportation \cite{DeutschHayden00, BedardTeleport}, entanglement swapping \cite{HorsmanVedral07Dev} and  superdense coding \cite{BedardABC}. And, as mentioned above and described in detail in \cite{Rubin2011, Rubin2022}, the DH transformation is essential for  establishing the locality of Everett HP QFT.

At the same time, a field-theoretic formulation is essential for the incorporation of relativity into quantum theory \cite{Weinberg95vol1}; and it is relativistic quantum field theory that gives the most complete  and empirically-verified description of the physical world available today. The extension of the present work to a relativistic quantum field theory may not prove to be straightforward (see, e.g., 
\cite{Wallacecomments, FalconeConti}), but since it is relativity that provides the strongest motivation for eschewing nonlocality in models of physics this is clearly an 
 important extension to investigate.

\zzz{\color{red}\bf START HERE SUNDAY}

Finally, we have referred throughout to probabilities ``associated'' with Everett copies. 
The question of the interpretation of probability, of understanding ``what kinds of things are probabilities'' \cite{SEPprobability}, predates quantum theory but becomes more pressing  in the quantum context. 
This issue is particularly acute in Everett quantum theory --- what does probability mean when all outcomes occcur?---and many possible resolutions have been and continue to be proposed; see, e.g.,  
\cite{Deutsch99, Barnumetal00, Rae09, Saunders10, Papineau10, Wallace10, GreavesMyrvold10, Kent10, Albert10, Price10, Schack10,  Vaidman11, SebensCarroll18}, \cite[Sec. 8]{Rubin21}.
The present author favors explanations for probabilistic phenomena in Everett quantum mechanics based on the preclusion of events corresponding to sufficiently small quantum amplitudes \cite{Geroch, BHZ06, Hsu12, Hsu17,   Hsu21}  and has presented a Heisenberg-picture-based proof-of-concept model \cite{Rubin21} in which preclusion accounts for probabilistic phenomena such as the second law of thermodynamics as well as for the subjective probability 
\cite{deFinetti17} encountered in day-to-day life.  It should be possible to incorporate this  approach 
into a Deutsch-Hayden-Everett field-theoretic model of the type presented here, but, as with the incorporation of relativity, 
this remains to be explored.

\zzz{
\section*{Appendix. 
  Analyzer orientation information}

In the present model the orientations of the analyzer axes $\vec{n}_{[1]}$\/ and  $\vec{n}_{[2]}$\/ along which the observers $\cO[1]$\/ and $\cO[2]$\/ determine whether the respective particles $\cS[1]$\/  and $\cS[2]$\/ are spin-up are fixed parameters of the interaction Hamiltonians
$\wh{H}^{\cO\cS[1]}_M$\/ and $\wh{H}^{\cO\cS[2]}_M$\/. 
So, information about $\vec{n}_{[1]}$\/
and $\vec{n}_{[1]}$\/ exists throughout time and space. This does not constitute nonlocality, any more than the fact that the coupling constant constant $\kappa$\/ is a fixed parameter of the interaction Hamitonians is a nonlocal feature. 

Still, one might desire a model in which information about the  analyzer axes is explicitly set locally at the initial time.\footnote{In particular, the author wishes to preclude accusations that the model relies on superdeterminism [cite Sabine etc.].}
This can be achieved by taking $\vec{n}_{[p]}$\/ to be an internal index of the operators  $\wh{\chi}_{[p]i}(\vec{x},t)$\/ in addition to the internal index $[p]$\/, 
\be
\wh{\chi}_{[p]i}(\vec{x},t) \rightarrow \wh{\chi}_{[p]i,\vec{n}[p]}(\vec{x},t).
\label{axisindex}
\ee
\xxx{axisindex}
That is, there is now a continuous infinity of fields indexed by both $[p]$\/ and $\vec{n}_{[p]}$\/.  (Since in the experiment analyzed  in the present paper we are only looking at two observers of different species, we can without loss of information suppress the index 
$\vec{n}_{[p]}$\/;
 $\cC[1]$\/ uses $\vec{n}_{[1]}$\/ and  $\cC[1]$\/ uses $\vec{n}_{[2]}$\/.) 
 There is no need to change the formulas (\ref{HOSpM})-
 -(\ref{phinp2})
 for the Hamiltonians $\wh{H}_M^{\cO\cS[p]}$\/  that control the interaction between 
 $\wh{\chi}_{[p]i,\vec{n}[p]}(\vec{x},t)$\/ and $\wh{\phi}_{[p]i}$\/.  The axis-orientation parameters 
 $\phi_{[p]}$\/ and $\theta_{[p]}$\/ that enter into  $\wh{H}_M^{\cO\cS[p]}$\/ are now not fixed by the theory  but, rather, enter through the fields $\wh{\chi}_{[p]i,\vec{n}[p]}(\vec{x},t)$\/ present in $\wh{H}_M^{\cO\cS[p]}$\/.

In the usual-representation HP the initial-time ($t=t_0$\/) field operators 
weighted with initial-time  wavefunctions act on the vacuum to incorporate into the HP state vector quanta  with locations and trajectories determined by the wavefunctions and with internal indices corresponding to the field operators, as in Sec. \ref{SecInitialState}.  In the DH HP representation 
\cite[Sec.~3]{Rubin2011}, \cite{Rubin2022} this information is not present in the state vector but resides purely in the field operators,\footnote{In the DH HP with auxiliary fields it is incorporated into the initial-time field operators in a local manner, as discussed in Sec. \ref{SubsecFTrout}.} and is present in field operators at $t > t_0$\/ by virtue of the time evolution of those field operators from $t=0$\/ via the local HP equations of motion. 
}

\section*{Appendix. 
  Analyzer orientation information}

In the EPRB model as presented above,  information about the initial locations, trajectories, species, spin states and  
states of awareness of quanta are present in the HP state vector (\ref{psiEPRBin}).  However, the orientations of the analyzer axes $\vec{n}_{[1]}$\/ and  $\vec{n}_{[2]}$\/ along which the observers $\cO[1]$\/ and $\cO[2]$\/ determine whether the respective particles $\cS[1]$\/  and $\cS[2]$\/ are spin-up are fixed parameters of the interaction Hamiltonians
$\wh{H}^{\cO\cS[1]}_M$\/ and $\wh{H}^{\cO\cS[2]}_M$\/. 
So, information about $\vec{n}_{[1]}$\/
and $\vec{n}_{[1]}$\/ exists throughout time and space by virtue of the nature of the interactions, a feature that might seem at odds with the notion of locality.

But,  this model is in fact, aside from compressed notation, identical to a model in which information about the  analyzer axes is explicitly set locally at the initial time and subsequently propagates locally.   

Take 
 $\vec{n}_{[p]}$\/ to be a continuous-valued internal index\/\footnote{As pointed out above, footnote \ref{compositefootnote}, the observer and comparator are not fundamental\cite{Tan2026a} but are composites of elementary quanta.} of the operator  
 $\wh{\chi}_{[p]i}(\vec{x},t)$
  in addition to the internal index $[p]$\/, 
\be
\wh{\chi}_{[p]i}(\vec{x},t) \rightarrow \wh{\chi}_{[p]i,\vec{n}[p]}(\vec{x},t).
\label{axisindex}
\ee
\xxx{axisindex}
Since in the EPRB experiment analyzed  in the present paper we are only looking at two observers each with a different value of $[p]$\/,  with $\cO[1]$\/ using $\vec{n}_{[1]}$\/ and  $\cO[1]$\/ using $\vec{n}_{[2]}$\/, we can without loss of information suppress the index 
$\vec{n}_{[p]}$\/, as has been done throughout this paper.

 There is no need to change the formulas (\ref{HOSpM})-
 -(\ref{phinp2})
 for the Hamiltonians $\wh{H}_M^{\cO\cS[p]}$\/  that control the interaction between 
 $\wh{\chi}_{[p]i,\vec{n}[p]}(\vec{x},t)$\/ and $\wh{\phi}_{[p]i}$\/.  The axis-orientation parameters 
 $\phi_{[p]}$\/ and $\theta_{[p]}$\/ that enter into  $\wh{H}_M^{\cO\cS[p]}$\/ are now not fixed by the theory  but, rather, enter through the fields $\wh{\chi}_{[p]i,\vec{n}[p]}(\vec{x},t)$\/ present in $\wh{H}_M^{\cO\cS[p]}$\/.

In the usual-representation HP (i.e., no DH transformation applied) the initial-time ($t=t_0$\/) field operators 
weighted with initial-time  wavefunctions act on the vacuum to incorporate into the HP state vector quanta  with locations and trajectories determined by the wavefunctions and with internal indices corresponding to the field operators.  E.g., $\int d^3\vec{x} \; \psi_g^{\cO[1]}(\vec{x})\;\wh{\chi}\da_{[1]0,\vec{n}[1]}(\vec{x})$\/ adds a observer that is of species 1, that responds to a particle spin-up along the axis $\vec{n}[1]$\/, is in the ready state ($i=0$\/) and has an initial location and a trajectory determined by $\psi_g^{\cO[1]}(\vec{x})$\/ (see (\ref{psiOpgx})).

In the DH HP representation 
\cite[Sec.~3]{Rubin2011}, \cite{Rubin2022} this information is not present in the state vector but resides purely in the field operators,\footnote{In the DH HP with auxiliary fields it is incorporated into the initial-time field operators in a local manner, as discussed in Sec. \ref{SubsecFTrout}.} and is present in field operators at $t > t_0$\/ by virtue of the time evolution of those field operators from $t=0$\/ via the local HP equations of motion.

\section*{Acknowledgments}

I would like to thank Jianbin Mao, Jacob A. Rubin and Allen J. Tino for many helpful discussions.
  
%
 
%

%

\zzz{
{\color{red}\bf /FIX THE COMPLEMENTARY-PROBABILITY PROBLEM}

{\color{red}\bf /First incorporate/unincorporate correction}

{\color{red}\bf /Redo ab initio the complementary probability}

{\color{red} \bf  /Move stuff re: DH from intro to discussion}

{\color{red}\bf /Expand intro re: Everett picture, Everett copies. Refer to Everett copies elsewhere.}

{\color{red}\bf /Refer to what's being computed as Clauser-Horne type of BI}

{\color{red}\bf /Put in other corrections pencilled in to Sept 29 printout}

{\color{red} \bf X In intro  list the 3 (at least) approximations.}

{\color{red} \bf / In discussion list the 3 (at least) approximations.}

{\color{red}\bf In discussion say something about Vaidman's  ``world.'' Look at Bedard papers, my first
probability paper. Maybe not in this paper\ldots}

{\color{red}\bf Less terse in setting up expressions for probability at beginning of Sec. 5}

{\color{red}\bf / Relation to Sorkin problem, ideal meas in FT; is Sorkin non-rel?---Reid-Schleier, Newton-Wigner are relativisitc (?) }

{\color{red}\bf / Relativity: Reed-Schlier, Newton Wigner, mention Wallace comment at talk}

{\color{red}\bf / Say something about prob, bring in my preclusion paper?}

{\color{red}\bf / (Look at Sorkin's papers and those following it.)}

 \zzz{\textcolor{red}{\bf Mention comments on detector inefficiency ``Bell EPR expt's'' and other Bell papers? Probably not\ldots Maybe there's something about detector inefficiency in Norsen.  Maybe later describe prev result with $\beta$\/ as ``partial measurement,''  put a footnote to that effect here.}}

\zzz{\textcolor{red}{\bf Remember: Look at relation of fermionic anticommutation to locality. Q: Do number densities commute at equal times? A: Bell BQFT says yes.}

\textcolor{red}{\bf / Near end, point out relation of result exactly matching ``qubit'' result to fact that BI's unrelated to quantum spreading.}}

\zzz{\color{red} \bf 
At the moment 12/4/26 I think this is only relevant for relativistic QFT, won't mention it here.  

We note that, since the present model is formulated to included only explicitly local (or at least effectively local) interactions it does not suffer from the 

The present model does not display nonlocal signaling related to Sorkin's impossible-measurements phenomenon. (Or, of course, by construction any other sort of nonlocality.)
The measurements that occur in the model differ from those in the impossible-measurement scenario in that they are effectively local 
rather than spread out over a spacetime region, and the regions in which the different measurement interactions occur are differently arranged with respect to one another; see, e.g., Fig. 1 in Borstein. ( .  It seems likely that Everett quantum field theory may in all situations avoid impossible-measurement problems because it does not make use of state vector reduction,  but this issue needs to be explored further.}

\mbox{}

\zzz{\color{red}\bf / mention Tan paper in section re: fields? cite my old paper.}

\mbox{}


\section*{Old ``uncompressed'' and other stuff}

commented out, not useful
\section*{Scrap notes below here}

commented out, not useful

}

\end{document}